\documentclass[conference,compsoc]{IEEEtran}

\newif\ifarxivmode
\arxivmodetrue

\usepackage[nocompress]{cite}

\usepackage{amsmath,amssymb,mathtools}
\usepackage{amsthm}
\usepackage{graphicx}
\usepackage{array}
\usepackage{booktabs}
\usepackage{xspace}
\usepackage{siunitx}
\usepackage{arydshln}

\usepackage{algorithmicx}
\usepackage[
  noEnd=true,
  indLines=true,
  italicComments=true,
  rightComments=false,
  commentColor=blue,
  beginComment={//\ },
  beginLComment={//\ },
  endLComment={}
]{algpseudocodex}

\newcommand{\AlgorithmFont}{\small}

\algrenewcommand\textproc{\texttt}
\algrenewcommand\algorithmicfunction{\textbf{Function}}
\algrenewcommand\algorithmicrequire{\textbf{Input:}}
\algrenewcommand\algorithmicensure{\textbf{Output:}}
\algrenewcommand\algorithmicforall{\textbf{foreach}}

\newlength{\AlgorithmCaptionIndent}
\algrenewcommand\algorithmicindent{1.1em}
\algrenewcommand\alglinenumber[1]{%
  \makebox[1.2em][r]{{\normalfont\scriptsize\bfseries #1}}%
}

\tikzset{
  algpxIndentLine/.style={
    draw=black!65,
    line width=0.35pt
  }
}

\newcounter{spalgorithm}

\newenvironment{ruledalgorithm}[1]{%
  \par\normalfont\AlgorithmFont\raggedright
  \refstepcounter{spalgorithm}%
  \hrule height 0.8pt
  \kern 2.5pt
  {%
    \setlength{\leftskip}{\AlgorithmCaptionIndent}%
    \noindent\textbf{Algorithm~\thespalgorithm:} #1\par
  }%
  \kern 1.5pt
  \hrule height 0.4pt
  \kern 2pt
}{%
  \par\kern 2pt
  \hrule height 0.8pt
}

\newif\ifafterfunctionheading
\afterfunctionheadingfalse

\makeatletter
\expandafter\apptocmd
  \csname\string\algpx@endCodeCommand\endcsname{%
    \ifafterfunctionheading
      \global\afterfunctionheadingfalse
      \vskip 2pt\relax
    \fi
  }{}{\PackageError{algorithm-header}{Failed to patch algpseudocodex}{}}
\makeatother

\newcommand{\FunctionHeading}[2]{%
  \Function{#1}{#2}:%
  \global\afterfunctionheadingtrue
}

\newcommand{\EndFunctionHeading}{%
  \EndFunction
}

\makeatletter
\apptocmd{\algpx@startCodeCommand}{\raggedright\leavevmode}{}{%
  \PackageError{algorithm-header}
    {Cannot install line-format hook}
    {Check the installed algpseudocodex version.}%
}
\makeatother

\usepackage[hidelinks]{hyperref}
\hypersetup{
  pdftitle={SPHENE: Rethinking Oblivious ANN Indexes with Differential Privacy}
}

\providecommand{\eps}{\varepsilon}
\providecommand{\mapname}{{\upshape\textsc{Sphene}}\xspace}

\theoremstyle{definition}
\newtheorem{definition}{Definition}
\theoremstyle{plain}
\newtheorem{proposition}{Proposition}
\newtheorem{theorem}{Theorem}
\newtheorem{lemma}{Lemma}

\begin{document}

\title{\mapname: Rethinking Oblivious ANN Indexes with Differential Privacy}

\ifarxivmode
  \author{%
    \IEEEauthorblockN{Xiaoyu HAN and Ke YI}
    \IEEEauthorblockA{The Hong Kong University of Science and Technology\\
      xhanbh@connect.ust.hk, yike@ust.hk}
  }
  \hypersetup{pdfauthor={Xiaoyu HAN, Ke YI}}
\else
  \author{}
  \hypersetup{pdfauthor={}}
\fi

\makeatletter
\ifarxivmode
  \renewcommand{\IEEEtitletopspaceextra}{-18pt}
  \renewcommand{\@IEEEauthorblockconfadjspace}{%
    0.4\@IEEEnormalsizeunitybaselineskip}
\fi
\makeatother

\maketitle

\begin{abstract}
Outsourcing large, sensitive vector datasets to the cloud is a common deployment model for approximate nearest-neighbor (ANN) search.
Encryption protects data contents, yet access patterns exposed during index operations can still leak information about the underlying records.
To mitigate this leakage, oblivious ANN indexes have been developed.
While full obliviousness (FO) enforces input-independent access traces, such protection often comes with substantial overhead.
This motivates a relaxation that selectively releases index metadata to guide search toward promising candidates, which improves index efficiency under formal privacy guarantees.

We present \mapname, an ANN index for server-side trusted execution environments (TEEs) that combines differentially private (DP) metadata releases with oblivious record processing, provably achieving differential obliviousness (DO) over TEE-internal and external access patterns.
The static inverted-file index uses DPLloyd-based hierarchical partitioning, with DP centroids guiding search over padded posting lists and DP capacities setting scan lengths.
Under a fixed lifetime privacy budget, dynamic \mapname controls noise inflation and expected padding by buffering incoming vectors, reusing geometry between sparse reconstructions, and continually releasing capacities via an adapted Binary Mechanism.
On Intel SGX, \mapname achieves average search speedups of 94.9\texttimes{} (static) and 89.9\texttimes{} (dynamic) over the FO baseline, with amortized write costs reduced by at least three orders of magnitude.
\end{abstract}

\section{Introduction}
Approximate nearest-neighbor (ANN) search over vector datasets underpins modern applications such as recommender systems~\cite{DBLP:conf/recsys/CovingtonAS16}, image recognition~\cite{DBLP:journals/ijcv/Lowe04}, and retrieval-augmented generation (RAG)~\cite{DBLP:conf/nips/LewisPPPKGKLYR020}.
As these datasets grow, their owners may outsource storage and processing to the cloud~\cite{DBLP:journals/pvldb/GuoLXYYLCXLLCQW22, DBLP:conf/sigmod/WangYGJXLWGLXYY21}, relying on ANN indexes to organize vectors for efficient search.
For vectors derived from secret documents or records, encryption protects their contents~\cite{DBLP:conf/sp/SongWP00, DBLP:conf/sosp/PopaRZB11}.
However, encryption alone falls short, since an adversary can exploit access patterns exposed during index operations to infer sensitive information about the underlying records~\cite{DBLP:conf/ccs/CashGPR15, DBLP:conf/ccs/KellarisKNO16}.
To counter this leakage, oblivious ANN indexes~\cite{DBLP:journals/popets/BoldyrevaT21, DBLP:conf/osdi/ZhuPZP25, DBLP:conf/eurosp/DasRCG26} have been proposed.
Full obliviousness (FO)~\cite{DBLP:conf/stoc/Goldreich87, DBLP:journals/jacm/GoldreichO96} requires identically distributed server-observable traces across same-sized private inputs.

In practice, trusted execution environments (TEEs)~\cite{DBLP:journals/iacr/CostanD16, DBLP:conf/eurosys/LeeKSAS20} are increasingly deployed on servers to execute index operations~\cite{DBLP:conf/sp/MishraPCCP18, DBLP:journals/corr/abs-2604-20401} while isolating code and data in hardware-protected memory.
This can reduce costly network round trips with the client.
Yet the host observes external storage accesses and may infer TEE-internal access patterns through page-table or cache side channels~\cite{DBLP:conf/sp/XuCP15, DBLP:conf/ches/MoghimiIE17, DBLP:conf/uss/Jia0K25}.

We seek an ANN index for TEEs that supports efficient construction and high-recall, low-latency search while protecting both internal and external access patterns.
To reduce search work, data-adaptive indexes~\cite{DBLP:journals/pami/MalkovY20, DBLP:conf/nips/ChenZWLLLYW21} exploit the data distribution to organize vectors and guide queries toward promising candidates.
FO, however, requires hiding this data dependence in observable construction and query accesses.

\smallskip
\noindent\textbf{Limitations of Existing Approaches.}
The inherent tension between ANN efficiency and obliviousness persists in existing approaches.
PP-AkNN~\cite{DBLP:journals/popets/BoldyrevaT21} pairs locality-sensitive hashing with oblivious maps, while Compass~\cite{DBLP:conf/osdi/ZhuPZP25} co-designs client-side graph traversal with oblivious RAM (\mbox{ORAM}).
BiSON~\cite{DBLP:conf/eurosp/DasRCG26} and Onyx~\cite{DBLP:journals/corr/abs-2604-20401} tailor ORAM--ANN designs for disks, whereas Hoss~\cite{DBLP:journals/corr/abs-2609-04522} uses private memory in GPU TEEs to reduce ORAM traffic.
Yet FO using ORAM or oblivious maps adds block transfers and storage maintenance, potentially at high computation and bandwidth cost.
For example, BiSON can be thousands of times slower than non-oblivious ANN indexes in search (see Section~\ref{sec:evaluation}).
MESS~\cite{DBLP:journals/corr/abs-2607-28999} instead relaxes access hiding by searching hierarchical navigable small-world (HNSW) graphs over perturbed binary embeddings, bounding leakage from the visible index and search transcripts.
To offset perturbation-induced ranking errors, it uses multiple graphs and more candidates for client-side reranking, adding construction and communication costs. 
Most of these designs retain trusted client-side computation, with local accesses hidden from the server.
Running it in a server-side TEE leaves internal access patterns outside their original guarantees; protecting them adds further costs.

\smallskip
\noindent\textbf{Rethinking Obliviousness.}
FO overhead is justified when all data characteristics must remain confidential, as in proprietary knowledge bases with business secrets.
If controlled aggregate disclosure is acceptable, applications like patient and genome similarity search~\cite{Lee2018PrivacyPreservingPS,DBLP:journals/popets/AsharovHLR18} can instead focus on individual record privacy.
This motivates us to explore whether FO can be relaxed in TEE-based ANN indexes.
Could releasing carefully chosen index metadata improve efficiency while providing rigorous privacy guarantees for the underlying data?
Differential privacy (DP)~\cite{DBLP:conf/icalp/Dwork06} offers a principled basis for releasing metadata to guide ANN search.

\smallskip
\noindent\textbf{Design Challenges.}
Using these metadata releases to build and operate an efficient ANN index while controlling access-pattern leakage, however, poses three challenges.

(1) Data-adaptive search needs accurate data-distribution information for high recall with low latency.
Yet DP noise can distort it, reducing recall or requiring more search work.

(2) Released information can enable efficient accesses, but its DP guarantee does not automatically cover the access patterns of index operations.
These operations must avoid additional leakage without negating the efficiency gains.

(3) As data evolve, fresh metadata can preserve search quality, but repeated releases must share a fixed lifetime privacy budget.
The index must balance freshness against cumulative privacy loss and ongoing private execution costs.

\smallskip
\noindent\textbf{Our Work.}
We address these challenges with \mapname, an ANN index for TEEs combining DP metadata with oblivious record processing.
It organizes vectors into padded posting lists, using released centroids to select posting lists and released capacities to set per-list scan lengths.
Its construction, maintenance, and query algorithms prevent further access-pattern leakage about private records beyond public inputs and released metadata.
These DP releases and all modeled internal and external access patterns jointly satisfy record-level DP, yielding differential obliviousness (DO)~\cite{DBLP:conf/soda/ChanCMS19, DBLP:conf/eurocrypt/ZhouSCM23}.

Our hierarchical partitioning combines coarse DPLloyd learning~\cite{DBLP:conf/pods/BlumDMN05, DBLP:conf/codaspy/SuCLBJ16} with randomized terminal refinement to form finer posting lists while mitigating DP noise effects.
For dynamic workloads, \mapname buffers incoming vectors and then routes them obliviously through a retained hierarchy between sparse rebuilds, limiting geometry releases and reconstruction-noise inflation.
It adapts the Binary Mechanism (BM) with vector-valued Gaussian noise to bound expected padding in continual capacity release.
The resulting index supports insertions, deletions, and updates while maintaining DO under a fixed lifetime privacy budget.

We summarize our main contributions as follows:
\begin{itemize}
    \item
    We design \mapname, a DP ANN index for TEEs with record-level DO jointly over released metadata plus modeled internal and external access patterns.
    
   \item
    We build a static inverted-file (IVF) index via our novel DPLloyd-based hierarchical partitioning.
    We further extend it to dynamic workloads with buffered insertion, using sparse reconstructions and Gaussian BM to bound noise inflation and expected padding.

    \item
    We formally prove privacy guarantees and deterministic capacity safety for \mapname.
    Our asymptotic analysis characterizes the insertion--query trade-off.
    
    \item
    We implement and evaluate \mapname on Intel SGX, including a parameter study.
    Against the FO baseline, it achieves average search speedups of $94.9\times$ (static) and $89.9\times$ (dynamic), while reducing amortized write costs by over three orders of magnitude.
\end{itemize}

\section{Background and Problem Setting}

\subsection{Approximate Nearest-Neighbor (ANN) Search}
Let $X\!=\!(\mathbf{x}_i)_{i=1}^{N}\!\in\!(\mathbb{R}^d)^N$, $[N]\!\triangleq\!\{1,\ldots,N\}$, and $\mathbf{q}\!\in\!\mathbb{R}^d$ be a query vector.
For a given proximity measure, let $\mathsf{NN}_K(\mathbf{q};X)\!\subseteq\![N]$ be the top-$K$ index set.
An ANN index returns $K$ indices $\widehat{\mathsf{NN}}_K(\mathbf{q};X)\!\subseteq\![N]$ and is evaluated by
\[
    \mathsf{Recall@}K
    =
        \bigl|
        \widehat{\mathsf{NN}}_K(\mathbf{q};X)
        \cap
        \mathsf{NN}_K(\mathbf{q};X)
        \bigr|
    \,/\,K.
\]

\subsection{Differential Privacy and R\'{e}nyi Accounting}

\begin{definition}[Differential Privacy~\cite{DBLP:journals/fttcs/DworkR14}]
Let $\simeq$ be a neighboring relation on an input space $\mathcal{X}$.
For $\eps\!\ge\!0$ and $\delta\!\in\![0,1)$, a randomized mechanism $\mathcal{M}\!:\!\mathcal{X}\!\rightarrow\!\mathcal{Y}$ is $(\eps,\delta)$-differentially private (DP) if, for all $\mathcal{D}\!\simeq\!\mathcal{D}'$ and all measurable $S\!\subseteq\!\mathcal{Y}$,
\[
    \Pr[\mathcal{M}(\mathcal{D})\in S]
    \le
    e^{\eps}\Pr[\mathcal{M}(\mathcal{D}')\in S]+\delta.
\]
\end{definition}

Setting $\delta\!=\!0$ yields pure $\eps$-DP.
Also, R\'enyi differential privacy (RDP) provides convenient accounting for privacy losses accumulated by private mechanisms on the same data.

\begin{definition}[R\'{e}nyi Differential Privacy~\cite{DBLP:conf/csfw/Mironov17}]
For $\alpha\!>\!1$, the R\'{e}nyi divergence between distributions $P$ and $Q$ is
\[
    D_\alpha(P\Vert Q)
    =
    (\alpha-1)^{-1}\ln
    \mathbb{E}_{z\sim Q}[(P(z)/Q(z))^\alpha].
\]
A randomized mechanism $\mathcal{M}$ satisfies $(\alpha,\rho)$-RDP if, for all neighboring inputs $\mathcal{D}\!\simeq\!\mathcal{D}'$, $D_\alpha(\mathcal{M}(\mathcal{D}) \Vert\mathcal{M}(\mathcal{D}'))\le\rho$.
\end{definition}

For any $\delta\!\in\!(0,1)$, $(\alpha,\rho)$-RDP implies $\bigl(\rho+\ln(1/\delta)/(\alpha-1),\delta\bigr)$-DP~\cite{DBLP:conf/csfw/Mironov17}.
In this work, we conduct privacy accounting in RDP and convert the resulting bound to $(\eps,\delta)$-DP.

\begin{definition}[$\ell_2$-Sensitivity~\cite{DBLP:journals/fttcs/DworkR14}]
The $\ell_2$-sensitivity of a vector-valued function $f$ mapping inputs to $\mathbb{R}^m$ is
\[
    \Delta_2 f
    \triangleq
    \sup_{\mathcal{D}\simeq\mathcal{D}'}
    \lVert f(\mathcal{D})-f(\mathcal{D}')\rVert_2.
\]
\end{definition}

\begin{proposition}[Gaussian Mechanism~\cite{DBLP:conf/csfw/Mironov17}]
\label{prop:gaussian-rdp}
For any $f$ with $\ell_2$-sensitivity $\Delta_2 f$ and $Z\!\sim\!\mathcal{N}(\mathbf{0},\sigma^2 I_m)$, the mechanism $\mathcal{M}(\mathcal{D})\!=\!f(\mathcal{D})\!+\!Z$ is $(\alpha,\alpha(\Delta_2 f)^2/(2\sigma^2))$-RDP for $\alpha\!>\!1$.
\end{proposition}

\begin{proposition}[Post-Processing~\cite{DBLP:conf/csfw/Mironov17}]
\label{prop:postprocessing}
If $\mathcal{M}$ satisfies $(\eps,\delta)$-DP (resp. $(\alpha,\rho)$-RDP) and $g$ is any randomized function of $\mathcal{M}$'s output, then $g\circ\mathcal{M}$ satisfies the same guarantee.
\end{proposition}

\begin{theorem}[Composition~\cite{DBLP:journals/fttcs/DworkR14,DBLP:conf/csfw/Mironov17}]
\label{theorem:composition}
Suppose $\{\mathcal{M}_i\}_{i=1}^{r}$ are $(\eps_i,\delta_i)$-DP (resp. $(\alpha,\rho_i)$-RDP for a common $\alpha$).
On the same input, their adaptive sequential composition is $(\sum_i\eps_i,\sum_i\delta_i)$-DP (resp. $(\alpha,\sum_i\rho_i)$-RDP).
If each $\mathcal{M}_i$ acts on a distinct block of a fixed partition and neighboring inputs differ in at most one block, their parallel composition is $(\max_i\eps_i,\max_i\delta_i)$-DP (resp. $(\alpha,\max_i\rho_i)$-RDP).
\end{theorem}

\subsection{Differential Obliviousness}
\begin{definition}[Differential Obliviousness (DO)~\cite{DBLP:conf/soda/ChanCMS19}]
\label{def:differential-obliviousness}
A randomized algorithm $\mathcal{A}$ is $(\eps,\delta)$-DO if, for all neighboring inputs $u\!\simeq\!u'$ and all measurable sets $S$ of executions,
\[
    \Pr[\mathsf{Exec}_{\mathcal{A}}(u)\in S]
    \le
    e^{\eps}\Pr[\mathsf{Exec}_{\mathcal{A}}(u')\in S]+\delta.
\]
Here, $u$ is a dataset or operation sequence; we view a stateful data structure as an algorithm on the latter.
The observable execution footprint $\mathsf{Exec}_{\mathcal{A}}(u)\!\coloneqq\! (\mathsf{Access}_{\mathcal{A}}(u),\mathsf{Leak}_{\mathcal{A}}(u))$ comprises the access pattern and other information leakage, such as output sizes and intentionally released statistics.
\end{definition}

Inspired by the joint view--output treatment of Zhou et al.~\cite{DBLP:conf/eurocrypt/ZhouSCM23}, this formulation extends access-pattern DO to cover the entire modeled execution footprint, aiding compositional analysis as earlier leakage may shape later access patterns.

By comparison, FO requires $\mathsf{Exec}_{\mathcal{A}}(u)$ to be identically distributed for all inputs of the same public shape.

\subsection{Oblivious Primitives}
\label{sec:obliprimitive}
By default, we implement simple data-dependent selections (e.g., min/max) with oblivious conditional moves.
We also use the following FO primitives throughout our design.

\smallskip
\noindent\textbf{Sorting.}
$\texttt{FOSort}$ sorts an array of $n$ records using Batcher's bitonic sorting network~\cite{DBLP:conf/afips/Batcher68} in $O(n\log^2 n)$ time.

\smallskip
\noindent\textbf{Compaction.}
$\texttt{FOCompact}$ moves marked records before unmarked ones using $\texttt{ORCOMPACT}$~\cite{DBLP:conf/ccs/SasyJG22} in $O(n\log n)$ time.
We typically call \texttt{FOCompact} with real records marked.

\smallskip
\noindent\textbf{Expansion.}
$\texttt{FOExpand}$ repeats $n$ records consecutively with multiplicities $\mathbf{m}\!\ge\!\mathbf{0}$ and pads with $\bot$ to public length $n_{\text{out}}\!\ge\!\lVert\mathbf{m}\rVert_1$.
Our extension of \texttt{OBLIVIOUS-EXPAND}~\cite{DBLP:journals/pvldb/KrastnikovKS20} with output padding takes $O(n\log^2 n+n_{\text{out}}\log n_{\text{out}})$ time.

\smallskip
\noindent\textbf{Aggregation.}
$\texttt{FOAggregate}$ uses Opaque's oblivious sort-and-filter aggregation~\cite{DBLP:conf/nsdi/ZhengDBPGS17}, which groups $n$ records by key and computes the aggregates in $O(n\log^2 n)$ time.

\smallskip
\noindent\textbf{Join.}
$\texttt{FOJoin}$ computes the primary-key--foreign-key (PK--FK) equi-join of two keyed arrays of total length $n$ in a public-length array.
It uses oblivious sort-merge from Opaque~\cite{DBLP:conf/nsdi/ZhengDBPGS17} and ObliDB~\cite{DBLP:journals/pvldb/EskandarianZ19} in $O(n\log^2 n)$ time.

\subsection{System and Security Model}
\label{sec:SystemSecurityModel}
\noindent\textbf{Data Outsourcing.}
We consider a client that outsources a sensitive vector dataset $X=(\mathbf{x}_i)_{i=1}^{N}$ to an untrusted server for storage and ANN search.
Each vector $\mathbf{x}_i\in\mathbb{R}^d$ has a unique identifier, and the server maintains an ANN index over $X$.
The client either uploads a static dataset for read-only ANN queries or interleaves ANN queries with valid writes: insertions of absent identifiers and updates/deletions of existing ones.
For dynamic workloads, $N_{\mathrm{max}}$ is a public lifetime bound on vector insertions and replacements.

To protect data in use, the server runs trusted code in a hardware-assisted TEE, e.g. Intel SGX/TDX~\cite{DBLP:journals/iacr/CostanD16,DBLP:journals/csur/ChengOVAGJFB24}, AMD SEV-SNP~\cite{DBLP:journals/queue/Kaplan23}, or RISC-V Keystone~\cite{DBLP:conf/eurosys/LeeKSAS20}.
Encrypted vectors and the ANN index are in untrusted storage, with blocks securely swapped into TEE-protected memory.
Each block is decrypted only upon TEE entry and re-encrypted with fresh randomness under a TEE-resident key before eviction.
All communication between the client and the TEE, including query responses, is end-to-end encrypted.

\smallskip
\noindent\textbf{Threat Model.}
We model the server as honest-but-curious: it follows the protocol but controls the untrusted software stack (host operating system, hypervisor, and storage), without physical access to TEE hardware.
Though unable to read TEE plaintext directly, it observes external I/O across the TEE boundary and may infer TEE-internal access patterns through page-table~\cite{DBLP:conf/sp/XuCP15}, cache~\cite{DBLP:journals/iacr/ZhangSSLH16}, or related side channels.
It also observes intentionally exposed metadata.
We trust the client and TEE-resident code, and assume secure TEE isolation and cryptographic primitives.
Fault injection~\cite{DBLP:conf/uss/TangSS17,DBLP:conf/uss/ChenVMDOG21}, denial of service~\cite{DBLP:conf/sp/WangLL0022}, active protocol deviations (e.g., tampering, rollback, replay)~\cite{DBLP:conf/sp/SchluterSBS24,DBLP:conf/osdi/AngelBCJLSS23}, and side-channel leakage beyond the modeled access traces (including ciphertext-value~\cite{DBLP:conf/sp/LiWW0TZ22} and timing leakage~\cite{DBLP:conf/uss/PudduSHC21}) are outside our scope.

\smallskip
\noindent\textbf{Protection Goals.}
Under this model, we seek a DP ANN index whose intentionally released, data-dependent metadata jointly satisfies $(\eps,\delta)$-DP across construction and maintenance.
Conditioned on public inputs and releases, all other TEE-internal and external access patterns during construction, maintenance, and query processing must be oblivious to private records.
Together, these requirements yield $(\eps,\delta)$-DO for the modeled server-observable execution.

For both DP and DO, static datasets are neighbors if they have equal cardinality and differ in at most one vector.
Valid dynamic write sequences are neighbors if they have the same length and operation-type sequence but differ in the private fields (record identifiers and vector values) of at most one write.
The query workload, its parameters, and how queries interleave with writes are identical across neighboring executions and public in the privacy model.
By design, we protect data owners' record contributions, not analysts' query privacy, while query processing must cause no server-visible leakage beyond public inputs and DP releases.
This scope aligns with DP work in official statistics~\cite{DBLP:conf/kdd/Abowd18}, healthcare analytics~\cite{DBLP:conf/edbt/DankarE12}, and legal-data publication~\cite{DBLP:conf/aicol/AllardBG20}.
Table~\ref{tab:Notation} summarizes the key notation used in this paper.

\begin{table}[!t]
\centering
\caption{Summary of key notation.}
\label{tab:Notation}
\small
\begin{tabular*}{\columnwidth}{@{}c@{\extracolsep{\fill}}l@{}}
\toprule
Notation & \multicolumn{1}{@{}c@{}}{Meaning} \\
\midrule
$N,\,N_{\mathrm{max}}$ & Dataset size and lifetime insertion/replacement limit \\
$d,\,C$ & Vector dimension and public norm bound \\
$K,\,n_{\mathrm{probe}}$ & Top-$K$ result count and number of lists probed \\
$\eps,\delta;\,\alpha,\rho$ & DP/DO parameters; RDP order and budget \\
$\beta,\,\delta_{\mathrm{rdp}}$ & Privacy-failure budget and RDP-to-DP $\delta$ term \\
$\boldsymbol{\mu}_j,\,\mathcal{P}_j,\,M$ & DP centroid, posting list $j$, and total list count \\
$n_j,\,c_j$ & Real-record count and released capacity of $\mathcal{P}_j$ \\
$\theta_{\mathrm{lloyd}},\,\theta_{\mathrm{post}}$ & Target sizes of coarse clusters and posting lists \\
$k,\,T$ & DPLloyd fanout and iterations per split \\
$B_I,\,B_H$ & Capacities of insertion and history buffers $\mathcal B_I,\,\mathcal B_H$ \\
$\tau,\,E_{\mathrm{max}}$ & Insertion-slot counter and epoch-count bound \\
\bottomrule
\end{tabular*}
\end{table}

\section{\mapname Overview}
\label{sec:SPHENEOverview}

\begin{figure*}[!t]
    \centering
    \includegraphics[width=\textwidth]{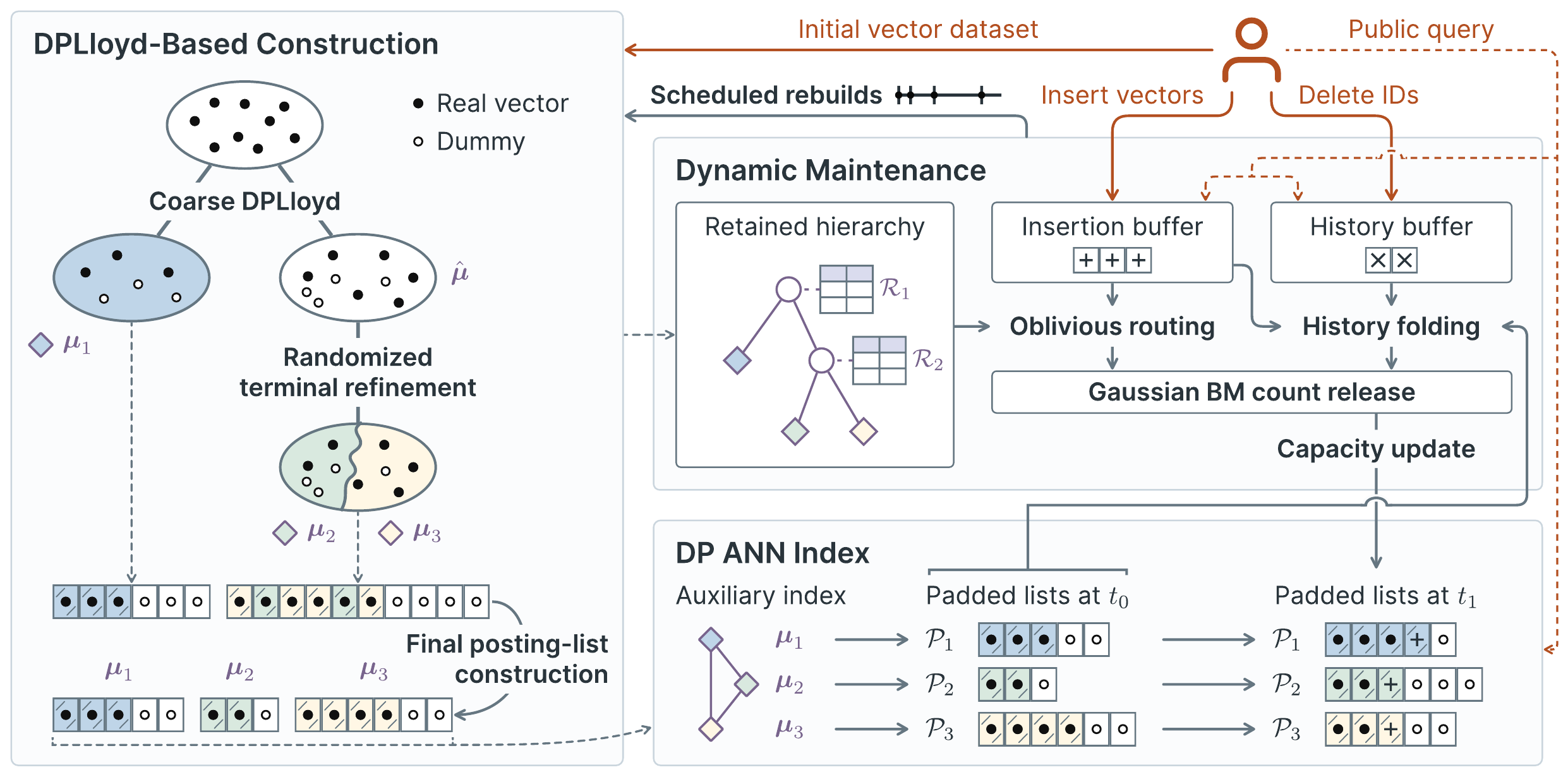}
    \caption{Overview of \mapname.}
    \label{fig:sphene-overview}
\end{figure*}

Figure~\ref{fig:sphene-overview} illustrates the index design.
Its DPLloyd-based hierarchical partitioning combines coarse geometry learning with randomized terminal refinement.
Each final centroid has an obliviously materialized posting list padded to its DP-released capacity, which upper-bounds its real-vector count.

The released geometry supports queries and insertions as follows.
For a public query, an auxiliary ANN index built by post-processing the DP-released final centroids identifies nearby posting lists.
The probed lists and their scan lengths depend only on public inputs and released metadata; \mapname scans them in full and selects results obliviously.

For private insertions, \mapname first buffers new vectors to amortize insertion costs; queries also examine this buffer.
\mapname retains the construction hierarchy to assign buffered vectors to posting lists.
Because the destinations depend on the private incoming vectors, routing must remain oblivious.
When reusing the partition, routing uses oblivious joins over the retained hierarchy's level-wise routing tables.

Incorporating buffered vectors changes list occupancies, while continual writes can make the partition less effective.
Independent releases of the updated per-list counts and frequent reconstruction would repeatedly charge earlier records against a fixed lifetime privacy budget.
\mapname therefore utilizes a vector-valued Gaussian BM for continual capacity release and schedules reconstructions at geometrically increasing insertion counts to refresh geometry.
The lifetime privacy budget is allocated across both mechanisms to cover all their releases over the entire write sequence.

Deletions are also handled lazily by appending tombstones to a history buffer, which queries consult for version resolution.
When this buffer fills, \texttt{HistoryFold} obliviously resolves versions across both buffers and all posting lists.
Updates combine deletion with buffered insertion.

\section{Design of the Static ANN Index}
\label{sec:StaticIndexDesign}
Static \mapname is an IVF-based DP ANN index:
\[
    \mathcal{I}_{\text{st}}
    =
    \Bigl(
        G,
        \{(\boldsymbol{\mu}_j,c_j,\mathcal{P}_j)\}_{j=1}^{M}
    \Bigr),
\]
where $\boldsymbol{\mu}_j \!\in\! \mathbb{R}^{d}$ is the DP centroid for posting list $\mathcal{P}_j$, $c_j$ its DP-released capacity, and $G$ an auxiliary ANN index over the $M$ centroids.
Each $\mathcal{P}_j$ contains exactly $c_j$ real or dummy records, hiding the true number of vectors assigned to $\boldsymbol{\mu}_j$.

\subsection{Vector Preprocessing}
\label{sec:VectorPreprocessing}
Our privacy guarantees rely mainly on Gaussian perturbation of vector statistics; calibrating this noise requires a public per-vector contribution bound.
We thus apply a fixed, data-independent preprocessing step to every indexed vector.

For $L_2$ search, given a public radius $C>0$, we clip each vector to the radius-$C$ ball via $\mathbf{x}\leftarrow\mathbf{x}\cdot\min\{1,C/\lVert\mathbf{x}\rVert_2\}$.
For cosine similarity search, we normalize vectors to unit norm via $\mathbf{x}\leftarrow\mathbf{x}/\lVert\mathbf{x}\rVert_2$.
Both leave the zero vector unchanged.
Under replace-one dataset adjacency, the $\ell_2$-sensitivity of vector statistics is bounded; e.g., that of the vector sum is at most $2C$, or $2$ after unit-norm normalization.

We apply the same preprocessing to all queries and inserted or replacement vectors.
Subsequent designs assume preprocessed inputs, with $C$ as the public norm bound.
We focus on $L_2$ distance, as maximizing cosine similarity is equivalent to minimizing $L_2$ distance for unit vectors.

\subsection{DPLloyd-Based Index Construction}
\label{sec:HierarchicalPartition}
\subsubsection{Partitioning Rationale}
An effective partition must learn dataset geometry while preserving locality for efficient ANN search.
Under DP, however, partition granularity creates a core dilemma.
Larger clusters reduce the selectivity of centroid-guided search~\cite{DBLP:conf/eccv/BaranchukBM18}, making relevant candidates harder to isolate.
Conversely, smaller clusters amplify the relative impact of DP noise, degrading geometric estimates and inflating padding overhead across more posting lists.

To mediate this tension, \mapname employs a DPLloyd-based hierarchical partition.
Inspired by SPANN's hierarchical balanced clustering~\cite{DBLP:conf/nips/ChenZWLLLYW21}, \mapname recursively partitions clusters exceeding a size threshold.
Unlike in the non-private setting, DP noise limits recursion depth: as clusters shrink, perturbations increasingly dominate their counts and vector sums, making further geometric learning unreliable.

Concretely, \mapname caps DPLloyd recursion at depth $l_{\text{max}}$ derived from a noise-tolerant coarse target size $\theta_{\text{lloyd}}$.
Beyond this depth, remaining large clusters are refined toward the finer target posting-list size $\theta_{\text{post}}$ using randomized centroids generated solely from public and DP-derived state.

\subsubsection{Construction Procedure}

\begin{figure}[!t]
\begin{ruledalgorithm}{Static index construction with RDP order $\alpha$, RDP budget $\rho$, and a separate privacy-failure budget $\beta$}
\label{alg:StaticHierarchy}
\begin{algorithmic}[1]
\setlength{\itemsep}{0.72pt}

\Statex \textbf{Input:} Dataset $X$; implicit clusters per split $k\!>\!1$, DPLloyd iterations $T$, target cluster size $\theta_{\text{lloyd}}$ and posting-list size $\theta_{\text{post}}$
\Statex \textbf{Output:} Static index $\mathcal{I}_{\text{st}}= \bigl(G,\{(\boldsymbol{\mu}_j,c_j,\mathcal{P}_j)\}_{j=1}^{M}\bigr)$

\vspace{0.3\baselineskip}

\FunctionHeading{BuildStaticIndex}{$X,\rho,\beta$}

\State\leavevmode\label{line:static:partition}%
$\bigl((\boldsymbol{\mu}_j)_{j=1}^{M},
X^{\$},\mathbf{a}^{\$},\mathbf{n}\bigr)\gets$
\Call{HierPart}{$X,3\rho/4,3\beta/4$}

\State\leavevmode\label{line:static:capacity}%
$(\mathbf{c},\_)\gets$
\Call{SafeCapRelease}
{$\mathbf{n},\allowbreak\rho/4,\beta/4$}

\State\leavevmode\label{line:static:materialize}%
$(\mathcal{P}_j)_{j=1}^{M}\gets$
\Call{ObliMaterialize}
{$X^{\$},\mathbf{a}^{\$},\mathbf{c},\mathbf{n}$}

\State\leavevmode\label{line:static:aux}%
Build $G$ over $(\boldsymbol{\mu}_j)_{j=1}^{M};\;$ \Return
$\bigl(G,\{(\boldsymbol{\mu}_j,c_j,\mathcal{P}_j)\}_{j=1}^{M}\bigr)$

\EndFunctionHeading

\vspace{0.3\baselineskip}

\FunctionHeading{HierPart}{$X,\rho_{\text{lloyd}},\beta_{\text{lloyd}}$}

\State\leavevmode\label{line:hier:init}%
$\mathcal{L}_{\text{cent}},\mathcal{L}_{\text{asg}}\gets\emptyset,\emptyset;\; l_{\text{max}}\gets \max\{0,\lceil\log_k(|X|/\theta_{\text{lloyd}})\rceil\}$

\State\leavevmode\label{line:hier:root}%
\Call{DPLloydSplit}
{$X,1,\mathbf{0},C,\rho_{\text{lloyd}},\beta_{\text{lloyd}}$}$; \;M\!\gets\!|\mathcal{L}_{\text{cent}}|$

\State\leavevmode\label{line:hier:compact}%
Concatenate $\mathcal{L}_{\text{asg}}$ as
$(X^{\$},\mathbf{a}^{\$})$ and apply \texttt{FOCompact}

\State\leavevmode\label{line:hier:counts}%
\texttt{FOAggregate} on $\mathbf{a}^{\$}$ to obtain per-leaf real counts $\mathbf{n}$

\State\leavevmode\label{line:hier:return}%
$(\boldsymbol{\mu}_j)_{j=1}^{M} \gets \mathcal{L}_{\text{cent}};\;$ \Return $\bigl((\boldsymbol{\mu}_j)_{j=1}^{M},X^{\$},\mathbf{a}^{\$},\mathbf{n}\bigr)$

\EndFunctionHeading

\vspace{0.3\baselineskip}

\FunctionHeading{DPLloydSplit}%
{$X_{\text{sub}},l,\boldsymbol{\mu}_{\text{parent}},r,
\rho_{\text{lloyd}},\beta_{\text{lloyd}}$}

\State\leavevmode\label{line:lloyd:mode}%
$(k',T')\gets(k,T)$ \textbf{if} $l\le l_{\text{max}}$ \textbf{else} $(\lceil |X_{\text{sub}}|/\theta_{\text{post}}\rceil,0)$

\State\leavevmode\label{line:lloyd:init}%
Randomly init $(\hat{\boldsymbol{\mu}}_i^{(0)})_{i=1}^{k'}$ within $r$ of $\boldsymbol{\mu}_{\text{parent}}$, $\|\hat{\boldsymbol{\mu}}_i^{(0)}\|_2\le C$

\State\leavevmode\label{line:lloyd:budget}%
$\rho_{\text{mech}}\gets \rho_{\text{lloyd}}\cdot (3\cdot4^{l-1}/(4^{l_{\text{max}}}-1))/(2T+1)$ \textbf{if} $l\le l_{\text{max}}$

\For{$t=1,\ldots,T'$}\label{line:lloyd:loop}%

\State\leavevmode\label{line:lloyd:assign}\label{line:lloyd:stats}%
In two fixed $|X_{\text{sub}}|\!\times\! k'$ scans, compute nearest-centroid assignments, then real counts $\mathbf{n}^{(t)}$ and vector sums $\mathbf{s}^{(t)}$

\State\leavevmode\label{line:lloyd:countnoise}%
$\tilde{\mathbf{n}}^{(t)}\gets\mathbf{n}^{(t)}+\mathcal{N}(\mathbf{0},(\alpha/\rho_{\text{mech}})I_{k'})$

\State\leavevmode\label{line:lloyd:sumnoise}%
$\tilde{\mathbf{s}}^{(t)}\gets\mathbf{s}^{(t)}+ \mathcal{N}(\mathbf{0},(2\alpha C^2/\rho_{\text{mech}})I_{k'd})$

\State\leavevmode\label{line:lloyd:update}%
$\hat{\boldsymbol{\mu}}_i^{(t)}\gets \Pi_C\bigl(\tilde{\mathbf{s}}_i^{(t)}/\max\{1,\tilde n_i^{(t)}\}\bigr)$ for all $i\in[k']$

\EndFor

\State\leavevmode\label{line:lloyd:finalassign}%
Compute final assignments $\mathbf{a}$ in a fixed scan ($\bot$ if dummy)

\If{$l>l_{\text{max}}$}\label{line:lloyd:terminal}%
    \State\leavevmode\label{line:lloyd:terminalmap}%
    Obliviously add $|\mathcal{L}_{\text{cent}}|$ to each non-$\bot$ entry of $\mathbf{a}$

    \State\leavevmode\label{line:lloyd:terminalappend}%
    Append $(\hat{\boldsymbol{\mu}}_i^{(T')}\hspace{-1pt})_{i=1}^{k'}\hspace{-1pt}$ to $\hspace{-1pt}\mathcal{L}_{\text{cent}}$ and $(X_{\text{sub}},\mathbf{a})\hspace{-1pt}$ to $\hspace{-1pt}\mathcal{L}_{\text{asg}}$; \Return
\EndIf

\State\leavevmode\label{line:lloyd:counts}%
Compute per-cluster real counts $\mathbf{n}$ from $\mathbf{a}$ in a fixed scan

\State\leavevmode\label{line:lloyd:failurebudget}%
$\beta_{\text{cap}}\gets \beta_{\text{lloyd}}\cdot (3\cdot4^{l-1}/(4^{l_{\text{max}}}-1))$

\State\leavevmode\label{line:lloyd:caprelease}%
$(\tilde{\mathbf{n}}_{+},\eta_{\text{up}})\gets$ \Call{SafeCapRelease} {$\mathbf{n},\rho_{\text{mech}},\beta_{\text{cap}}$}

\State\leavevmode\label{line:lloyd:materialize}%
$(X_i)_{i=1}^{k'}\gets$ \Call{ObliMaterialize} {$X_{\text{sub}},\mathbf{a},\tilde{\mathbf{n}}_{+},\mathbf{n}$}

\For{$i=1,\ldots,k'$}\label{line:lloyd:children}%
    \State\leavevmode\label{line:lloyd:radius}%
    $r_i\gets\frac{1}{2}\min_{j\ne i}
    \|\hat{\boldsymbol{\mu}}_i^{(T')}
    -\hat{\boldsymbol{\mu}}_j^{(T')}\|_2$

    \If{$[\tilde{\mathbf{n}}_{+}]_i
    \le\theta_{\text{post}}+\eta_{\text{up}}$}\label{line:lloyd:stop}%
        \State\leavevmode\label{line:lloyd:leaftags}%
        Obliviously set $\mathbf{a}_i\!\gets\!|\mathcal{L}_{\text{cent}}|\!+\!1$ \textbf{if} entry is real, \textbf{else} $\bot$

        \State\leavevmode\label{line:lloyd:leafappend}%
        Append $\hat{\boldsymbol{\mu}}_i^{(T')}$ to
        $\mathcal{L}_{\text{cent}}$ and $(X_i,\mathbf{a}_i)$
        to $\mathcal{L}_{\text{asg}}$
    \Else\label{line:lloyd:recurse}%
\, \Call{DPLloydSplit} {$X_i,l\!+\!1,\hat{\boldsymbol{\mu}}_i^{(T')},r_i, \rho_{\text{lloyd}},\beta_{\text{lloyd}}$} \EndIf
\EndFor
\EndFunctionHeading

\end{algorithmic}
\end{ruledalgorithm}
\end{figure}

Algorithm~\ref{alg:StaticHierarchy} summarizes static construction.
Appendix~\ref{app:ConstructionHelpers} details \texttt{SafeCapRelease} and \texttt{ObliMaterialize}.
Notably, \texttt{HierPart}'s hierarchy is retained for insertion routing in the dynamic extension (see Section~\ref{sec:ObliHierRoute}).
Each vector $\mathbf{x}$ has a unique identifier $\mathsf{id}$, which we omit from notation unless required.
The public RDP order $\alpha\!>\!1$ and fixed public partition parameters are implicit in procedure signatures and calls.
Throughout, equal-distance ties favor the first candidate in scan order.

\smallskip
\noindent\textbf{Coarse DPLloyd.}
\texttt{HierPart} initializes $\mathcal{L}_{\text{cent}},\mathcal{L}_{\text{asg}},l_{\text{max}}$ as shared state and calls \texttt{DPLloydSplit} at the root (Lines~\ref{line:hier:init}--\ref{line:hier:root}).
At each level $l\!\le\! l_{\text{max}}$, the split randomly initializes $k\!>\!1$ child centroids within radius $r$ of the parent centroid $\boldsymbol{\mu}_{\text{parent}}$ (Line~\ref{line:lloyd:init}).
For recursive splits, $r$ is half the distance to the nearest sibling centroid (Lines~\ref{line:lloyd:radius} and~\ref{line:lloyd:recurse}), confining initialization to the parent's Voronoi cell among its siblings.

To mitigate the growing impact of noise as clusters become smaller, \mapname allocates more privacy budget to deeper recursion levels (Line~\ref{line:lloyd:budget}).
Each DPLloyd iteration employs two fixed-shape $|X_{\text{sub}}|\times k'$ scans (hereafter, fixed scans): the first assigns every entry, including dummies, to its nearest current centroid; the second aggregates per-cluster counts and vector sums, with only real vectors contributing (Line~\ref{line:lloyd:assign}).
The counts and sums are each perturbed with Gaussian noise to update DP centroids (Lines~\ref{line:lloyd:countnoise}--\ref{line:lloyd:sumnoise}), which are then projected by $\Pi_C$ onto the radius-$C$ ball (Line~\ref{line:lloyd:update}).
After $T$ iterations, a fixed scan computes $\mathbf{a}$ from the updated centroids for materialization and recursion (Line~\ref{line:lloyd:finalassign}).

\smallskip
\noindent\textbf{Child-Cluster Capacity Release.}
Exact child-cluster counts are data-dependent and would be exposed through observable loop bounds and workspace sizes during recursion; therefore, they require DP obfuscation.
However, symmetric Gaussian noise introduces a practical challenge: it may underestimate the true counts, leaving insufficient space to accommodate all real vectors.
Accordingly, \texttt{DPLloydSplit} invokes \texttt{SafeCapRelease} on the local child-count vector $\mathbf{n}$ to release safe child-cluster capacities (Line~\ref{line:lloyd:caprelease}).

Given the RDP and privacy-failure budgets $(\rho_{\text{cap}},\beta_{\text{cap}})$, \texttt{SafeCapRelease} perturbs each count with independent $\mathcal N(0,\alpha/\rho_{\text{cap}})$ noise and derives the upward shift
\[
\eta_{\text{up}}=\sqrt{2\alpha\ln(2/\beta_{\text{cap}})/\rho_{\text{cap}}}.
\]
After adding the shift and rounding up to integers, it takes the larger of each candidate and its true count, returning $(\tilde{\mathbf{n}}_{+},\eta_{\text{up}})$.
This true-count fallback ensures sufficient capacity for all real vectors.
At each level, a replacement affects at most two child counts, and the Gaussian tail bound limits each affected count's one-sided failure probability to $\beta_{\text{cap}}/2$.

\smallskip
\noindent\textbf{Oblivious Child-Cluster Materialization.}
Given records $X$, assignments $\mathbf{a}$, true counts $\mathbf{n}$, and released capacities $\tilde{\mathbf{n}}_{+}$, \texttt{ObliMaterialize} constructs an array $X_i$ of length $[\tilde{\mathbf{n}}_{+}]_i$ for each child $i$.
It uses \texttt{FOExpand} to create assignment-tagged padding dummies with multiplicities $\tilde{\mathbf{n}}_{+}-\mathbf{n}$, then adds unassigned positions to form a staging array of length $\|\tilde{\mathbf{n}}_{+}\|_1$.
Reversing the array moves these positions to the front.
Since real vectors precede inherited dummies in $X$, a fixed scan over all staging positions copies the corresponding real input vectors and their assignments using oblivious conditional moves, without carrying over inherited dummies.
The procedure then uses \texttt{FOSort} to order the array by assignment, dummy status, and vector ID in ascending order, with unassigned entries last and real vectors first within each child cluster.
Splitting at the prefix sums of released capacities returns the child arrays $(X_i)_{i=1}^{|\mathbf{n}|}$.

Within \texttt{DPLloydSplit}, each materialized child cluster is retained as a final cluster (a logical leaf) if its released capacity does not exceed $\theta_{\text{post}}+\eta_{\text{up}}$ (thus requiring its noisy count to be at most $\theta_{\text{post}}$); otherwise, it is recursively refined.
For each retained leaf, \mapname assigns its real records the next global leaf ID and appends its centroid to $\mathcal{L}_{\text{cent}}$ and its assignment-tagged array $(X_i,\mathbf{a}_i)$ to $\mathcal{L}_{\text{asg}}$ (Lines~\ref{line:lloyd:stop}--\ref{line:lloyd:recurse}).

\smallskip
\noindent\textbf{Randomized Terminal Refinement.}
When $l>l_{\text{max}}$, terminal refinement sets $T'\!=\!0$ and uses $k'\!=\!\lceil |X_{\text{sub}}|/\theta_{\text{post}}\rceil$ as a fanout heuristic (Line~\ref{line:lloyd:mode}).
It runs a fixed nearest-centroid scan over the $k'$ random centroids, without DPLloyd updates or additional privacy cost (Lines~\ref{line:lloyd:init} and~\ref{line:lloyd:finalassign}).
Assignments are remapped to global leaf IDs, and all $k'$ clusters become leaves, with their centroids appended to $\mathcal{L}_{\text{cent}}$ and the shared assignment-tagged array $(X_{\text{sub}},\mathbf{a})$ to $\mathcal{L}_{\text{asg}}$ (Lines~\ref{line:lloyd:terminalmap}--\ref{line:lloyd:terminalappend}).

\smallskip
\noindent\textbf{Final Posting-List Construction.}
With all leaves collected, \texttt{HierPart} concatenates assignment-tagged arrays in $\mathcal{L}_{\text{asg}}$, applies \texttt{FOCompact} to place real vectors before dummies, and uses our extended \texttt{FOAggregate} on a copy of $\mathbf{a}^{\$}$ to compute final per-leaf real counts $\mathbf{n}$ (zero for empty leaves) without scanning all $M$ leaves for each record.
It then returns the centroids, tagged records, and counts to \texttt{BuildStaticIndex} (Lines~\ref{line:hier:compact}--\ref{line:hier:return}).
Since capacities determine posting-list lengths and scan costs, \mapname reserves $\rho/4$ and $\beta/4$ for this one-shot release to limit padding.
Finally, \texttt{SafeCapRelease} and \texttt{ObliMaterialize} construct a length-$c_j$ posting list $\mathcal{P}_j$ for each leaf $j$ (Lines~\ref{line:static:capacity}--\ref{line:static:materialize}).

\smallskip
\noindent\textbf{Auxiliary Index Construction.}
As a post-processing step, \mapname builds $G$ over $(\boldsymbol{\mu}_j)_{j=1}^{M}$ for centroid search (Line~\ref{line:static:aux}).
$G$ may be any suitable ANN structure; ours uses HNSW.

\subsubsection{Parameter Guidance}
\label{sec:ParameterGuidance}
We first choose $\theta_{\text{post}}$ based on padding overhead.
Under the dedicated final budgets, expected padding per posting list is $O\bigl(1\!+\!\sqrt{\alpha\log(2/\beta)/\rho}\bigr)$.
In a common regime with $\eps\!=\!\Theta(1)$ and $\delta\!=\!N^{-c}$ ($c\!>\!1$), allocating fixed fractions of $\delta$ to RDP conversion and the failure ledger yields $\beta\!=\!\Theta(N^{-c})$; choosing $\alpha\!=\!\Theta(\log N)$ allows $\rho\!=\!\Theta(1)$.
This yields $O(\log N)$ expected padding; setting $\theta_{\text{post}}\!=\!\Omega(\log N)$ keeps it within a constant fraction of target posting-list size and limits storage and scan overhead.

For $\theta_{\text{lloyd}}$, a heuristic is to choose a coarse target at least $\theta_{\text{post}}$ while requiring, under a simple balanced-split model, the average deepest-level count $N/k^{l_{\text{max}}}$ to dominate the count-noise scale $O(\sqrt{\alpha T/\rho})$, thereby setting the deepest DPLloyd level before terminal refinement.
The geometry--noise trade-off favors moderate constants for $k$ and $T$ (e.g., $k\!=\!32$, $T\!=\!4$ in our implementation): increasing either can improve geometric fit, but large $k$ may produce low-count or empty children with unreliable statistics, while large $T$ reduces budget per release.
Exact settings can be tuned using public dataset characteristics and a public validation set.

\subsection{Query Processing}
\label{sec:StaticQuery}
Given a public query $\mathbf q$, \texttt{ANNSearch} searches $G$ for $n_{\mathrm{probe}}$ nearby DP centroids and forms $\mathcal L_{\mathrm{probe}}$ by concatenating the selected posting lists in full.
It initializes a length-$K$ buffer with $(\bot,+\infty)$ entries and scans $\mathcal L_{\mathrm{probe}}$ once.
Every entry receives the same distance computation, using $\mathbf0$ for dummies; an oblivious move keeps its ID--distance pair if real and uses $(\bot,+\infty)$ otherwise.
Each candidate traverses a fixed $K$-step oblivious compare-and-swap scan, keeping closer candidates earlier and propagating displaced entries to later positions.
Finally, \texttt{ANNSearch} returns the $K$ buffered IDs, with $\bot$ padding if needed.
Because each real vector belongs to one posting list, no deduplication is needed.

Here, $n_{\mathrm{probe}}$ controls the recall--latency trade-off and should be tuned for each application.
The fixed $K$-step pass is suited to small-$K$ settings: it keeps only the current $K$ closest candidates and avoids sorting all probed entries.
As $K$ grows, however, each candidate must traverse a longer buffer.
For large $K$, particularly when $K\gtrsim(\log_2|\mathcal L_{\mathrm{probe}}|)^2/4$, one can instead materialize the scored candidates, obliviously sort them by distance, and return the first $K$ IDs.
This alternative uses more workspace but avoids a full $K$-step pass for every scored candidate.

\subsection{Privacy, Obliviousness, and Capacity Safety}
\label{sec:StaticAnalysis}
The released metadata also includes the intermediate centroids and child-cluster capacities from the construction hierarchy.
DP protects this metadata, not plaintext posting-list contents; DO covers index construction and subsequent public-query processing.
Capacity safety means that released capacities never underestimate their real-vector counts.

For Algorithm~\ref{alg:StaticHierarchy}, let $\alpha\!>\!1$, $\rho\!>\!0$, $\beta\!\in\!(0,1)$, and $\delta_{\mathrm{rdp}}\!\in\!(0,1-\beta)$, and set $\eps=\rho+\ln(1/\delta_{\mathrm{rdp}})/(\alpha-1)$.

\begin{theorem}
\label{thm:StaticPrivacy}
Under replace-one dataset adjacency, static \mapname is an $(\eps,\delta_{\mathrm{rdp}}\!+\!\beta)$-DP ANN index.
Its construction and subsequent public-query processing satisfy $(\eps,\delta_{\mathrm{rdp}}\!+\!\beta)$-DO, and capacity safety holds deterministically.
\end{theorem}

\begin{proof}[Proof sketch]
A complete proof of this theorem appears in Appendix~\ref{app:StaticPrivacy}.
For the DP claim, condition on prior releases and consider all active splits at one coarse level jointly.
A replacement changes at most two count coordinates and two sum blocks, giving sensitivities $\sqrt2$ and $2C$, respectively.
By Proposition~\ref{prop:gaussian-rdp}, each Gaussian perturbation incurs at most $\rho_{\mathrm{mech}}$ RDP cost, with $2T+1$ perturbations per coarse level.

True-count fallback requires separate accounting.
Since child clusters are disjoint, a replacement changes at most two count coordinates, while all others have identical distributions even with fallback.
For each affected coordinate, $Z\!\sim\!\mathcal N(0,\alpha/\rho_{\mathrm{mech}})$ satisfies $\Pr[Z\!+\!\eta_{\mathrm{up}}\!\le\!0]\!\le\!\beta_{\mathrm{cap}}/2$ by the Gaussian tail bound.
A union bound limits total tail-event probability to $\beta_{\mathrm{cap}}$, charged to this level's privacy-failure ledger.
Outside these events, shifting and rounding up an affected noisy count gives enough capacity for both neighboring true counts, so fallback leaves it unchanged.

Level-weighted budgets sum to at most $3\rho/4$ Gaussian RDP cost and $3\beta/4$ privacy-failure probability; the coarse stage is skipped when $l_{\mathrm{max}}\!=\!0$.
Terminal fanouts and randomized centroids use prior releases and public parameters at no privacy cost.
The final capacity release uses the remaining $\rho/4$ and $\beta/4$; building $G$ is post-processing.
Gaussian composition and conversion to DP, with excluded probability charged separately, yield $(\eps,\delta_{\mathrm{rdp}}\!+\!\beta)$-DP.

For capacity safety, \texttt{SafeCapRelease} ensures $\tilde{\mathbf n}_{+}\!\ge\!\mathbf n$ coordinatewise.
For DO, conditioned on public inputs and released metadata, construction uses fixed-shape scans and FO primitives (Section~\ref{sec:obliprimitive}).
In public-query processing, the query and $G$ determine probing; each probed list is scanned to its released capacity, with identical distance computation and fixed $K$-step buffer updates for real and dummy entries.
The joint execution footprint is obtained by post-processing released metadata, so static \mapname is $(\eps,\delta_{\mathrm{rdp}}\!+\!\beta)$-DO.
\end{proof}

\section{From Static to Dynamic \mapname}
\label{sec:DynamicIndexDesign}
This section extends static \mapname into a dynamic ANN index while preserving the DP and DO guarantees.

\subsection{Continual Insertion}
\label{sec:DynamicInsertion}
In non-oblivious settings, a static IVF-based ANN index can be readily extended to support dynamic insertions. 
In practice, each incoming vector is directly inserted into an existing posting list (e.g., that of its nearest centroid). 
When lists become imbalanced or the underlying data distribution shifts, the index is reconstructed from the updated dataset.

Nevertheless, adapting this idea to a dynamic DO ANN index (i.e., dynamic \mapname) is non-trivial for two reasons.
First, under a fixed index, the destination posting list depends on the private incoming vector, so revealing it would leak information about the underlying dataset.
A naive approach accesses the entire index to hide the destination but incurs substantial overhead.
Second, deciding how often to reconstruct the index creates a core tension.
Frequent reconstruction can rebalance posting lists and adapt to distribution shifts, helping preserve recall and query efficiency.
Yet doing so releases fresh data-dependent metadata at a privacy cost.
Under uniform allocation of a fixed RDP budget, the Gaussian noise scale grows with the square root of the reconstruction count and can severely degrade utility.

\subsubsection{Buffered Insertion}
For insertion-only workloads, dynamic \mapname combines buffered insertion with sparse reconstruction at power-of-two \emph{logical slots}.
The public slot counter $\tau$ increments whenever insertion buffer $\mathcal B_I$ reaches its fixed public capacity $B_I$; the buffered vectors are incorporated together to amortize oblivious insertion costs.
Each reconstruction starts an \emph{epoch} lasting until the next rebuild.
We use the public upper bound $N_{\mathrm{max}}$ from Section~\ref{sec:SystemSecurityModel} to derive an epoch bound $E_{\mathrm{max}}$ for lifetime privacy-budget allocation.
For unbounded writes, one could use summable epoch shares for both lifetime budgets $(\rho,\beta)$, e.g., $6/(\pi^2 i^2)$ for epoch $i\ge1$, an extension outside the scope of the present work.
The first full buffer triggers reconstruction.

We retain the released hierarchy in level-wise routing tables $\mathcal R$, mapping parents to child IDs and centroids.
The insertion state is $(\mathcal I_{\mathrm{st}},\mathcal B_I,\mathcal R,\mathcal S,\tau)$, comprising the base index $\mathcal I_{\mathrm{st}}$ and Gaussian BM state $\mathcal S$ for continual capacity release.
$\mathcal S$ stores true posting-list counts $\mathcal S.\mathbf n$, excluding buffered vectors, and caches the latest noisy counts $\mathcal S.\tilde{\mathbf n}$ and two-sided bound $\mathcal S.\eta_{\mathrm{bm}}$.
Its public release index $\mathcal S.t$ and horizon $\mathcal S.h$ are local to the epoch, with the horizon including the initial release of the epoch's base counts.

Algorithm~\ref{alg:DynamicInsertion} shows insertion from an empty index under lifetime privacy parameters $(\alpha,\rho;\beta)$.
We use \texttt{Rebuild} to incorporate the buffer, refresh the base index and routing tables, and start a BM epoch with horizon $\mathcal S.h$ (Section~\ref{sec:BufferedSparseReconstruction}).
Public parameters and shared state are implicit where clear.

\begin{figure}[!t]
\begin{ruledalgorithm}{Insertion with privacy parameters $(\alpha,\rho;\beta)$}
\label{alg:DynamicInsertion}
\begin{algorithmic}[1]
\setlength{\itemsep}{0.72pt}
\Statex \textbf{Input:} Vector $\mathbf x$;\quad \textbf{State:} $(\mathcal I_{\mathrm{st}},\mathcal B_I,\mathcal R,\mathcal S,\tau)$ updated in place
\vspace{0.3\baselineskip}
\State\leavevmode\label{line:insert:init}%
$\mathcal I_{\mathrm{st}}\!\gets\!\bot$, $\mathcal B_I,\mathcal R,\mathcal S\!\gets\!\emptyset$, $\tau\!\gets\!0$;
$E_{\mathrm{max}}\!\gets\!\lfloor\log_2\lceil N_{\mathrm{max}}/B_I\rceil\rfloor\!+\!1$

\FunctionHeading{InsertVector}{$\mathbf x,\rho,\beta$}
\State\leavevmode\label{line:insert:buffer}%
Append vector $\mathbf x$ to buffer $\mathcal B_I$; \;\textbf{if} $|\mathcal B_I|<B_I$ \textbf{then} \Return

\State\leavevmode\label{line:insert:clock}%
$\tau\gets\tau+1$; $\mathcal S.h\gets2^{\lfloor\log_2\tau\rfloor}$; $\rho_{\mathrm{rb}}\gets\rho_{\mathrm{bm}}\gets\rho/(2E_{\mathrm{max}})$

\State\leavevmode\label{line:insert:budgets}%
$(\beta_{\mathrm{rb}},\beta_{\mathrm{bm}})\gets(3\beta/4,\beta/4)/E_{\mathrm{max}}$



\If{$\tau\!=\!2^{\lfloor\log_2\tau\rfloor}$}\label{line:insert:rebuildtest}%
  \ \Call{Rebuild}{$\rho_{\mathrm{rb}},\beta_{\mathrm{rb}},\rho_{\mathrm{bm}},\beta_{\mathrm{bm}}$}; \Return
\EndIf

\State\leavevmode\label{line:insert:route}%
$(\mathbf a_{\mathcal B_I},\boldsymbol\Delta^+)\gets$ \Call{ObliHierRoute}{$\mathcal R,\mathcal B_I$}

\State\leavevmode\label{line:insert:lower}%
$\check{\mathbf n}\!\gets\!\max\{\mathbf0,\min\{\mathcal S.\mathbf n,
\lfloor\hspace{-0.5pt}\mathcal S.\tilde{\mathbf n}\!-\!\mathcal S.\eta_{\mathrm{bm}}\mathbf1\hspace{-0.5pt}\rfloor\hspace{-0.5pt}\}\hspace{-0.5pt}\}$
\Comment{prior BM state}

\State\leavevmode\label{line:insert:tails}%
Move tagged tails $\mathcal P_j[\check n_j\!+\!1\!\hspace{-0.5pt}:\!\hspace{-0.5pt}c_j]$ and $(\hspace{-0.5pt}\mathcal B_I,\mathbf a_{\mathcal B_I}\!)$ into $(\hspace{-1pt}X^{\$}\hspace{-0.75pt},\hspace{-0.75pt}\mathbf a^{\$}\hspace{-1pt})$

\State\leavevmode\label{line:insert:compact}%
\texttt{FOCompact} $(X^{\$},\mathbf a^{\$});\;\mathcal B_I\gets\emptyset;\;\mathcal S.t\gets\mathcal S.t+1$

\State\leavevmode\label{line:insert:capacity}%
$\mathbf c'\!\gets\!$ \Call{BMCapRelease}{$\mathcal S,\hspace{-0.75pt}\boldsymbol\Delta^+\!,\hspace{-0.75pt}\rho_{\mathrm{bm}},\hspace{-0.75pt}\beta_{\mathrm{bm}}$}
\Comment{add $\boldsymbol\Delta^+\!$ to $\mathcal S.\mathbf n$}

\State\leavevmode\label{line:insert:materialize}%
$(\mathcal T_j)_{j=1}^{M}\gets$
\Call{ObliMaterialize}
{$X^{\$},\mathbf a^{\$},
\mathbf c'\!-\!\check{\mathbf n},
\mathcal S.\mathbf n\!-\!\check{\mathbf n}$}

\State\leavevmode\label{line:insert:append}%
$\mathcal P_j\gets\mathcal P_j\Vert\mathcal T_j$ for all $j\in[M]; \;\mathcal I_{\mathrm{st}}.\mathbf c\gets\mathbf c'$

\EndFunctionHeading
\end{algorithmic}
\end{ruledalgorithm}
\end{figure}

At non-reconstruction slots, \texttt{ObliHierRoute} reuses the partition to return buffered-vector assignments $\mathbf a_{\mathcal B_I}$ and per-list count deltas $\boldsymbol\Delta^+$ (Line~\ref{line:insert:route}; Section~\ref{sec:ObliHierRoute}).
Using prior BM state, the algorithm computes nonnegative count lower bounds $\check{\mathbf n}$ with true-count fallback, identifying all-real heads in real-before-dummy lists (Line~\ref{line:insert:lower}).
It moves tagged tails and buffered vectors into $(X^{\$},\mathbf a^{\$})$, retaining heads intact, then obliviously compacts them and clears $\mathcal B_I$ (Lines~\ref{line:insert:tails}--\ref{line:insert:compact}).
\texttt{BMCapRelease} updates $\mathcal S.\mathbf n$ and releases capacities $\mathbf c'$ (Line~\ref{line:insert:capacity}; Section~\ref{sec:BMCapacityRelease}).
\texttt{ObliMaterialize} constructs tails with capacities $\mathbf c'\!-\!\check{\mathbf n}$ and true counts $\mathcal S.\mathbf n\!-\!\check{\mathbf n}$; $\Vert$ appends each tail in place to its retained head, preserving real-before-dummy order (Lines~\ref{line:insert:materialize}--\ref{line:insert:append}).
Routing tables $\mathcal R$ and index $G$ are unchanged.
Queries also scan $\mathcal B_I$ and otherwise follow Section~\ref{sec:StaticQuery}; before the first rebuild, they scan only $\mathcal B_I$.

\subsubsection{Oblivious Hierarchical Routing}
\label{sec:ObliHierRoute}
When reusing the partition, \texttt{ObliHierRoute} routes every buffered vector from the root, selecting the nearest child at each level until its leaf ID is determined.
Since routing decisions depend on distances between private vectors and child centroids, naive traversal would reveal sensitive data-dependent routes.
Accordingly, \texttt{ObliHierRoute} routes all the buffered vectors through successive level-wise oblivious joins.

\begin{figure}[!t]
    \centering
    \includegraphics[width=\columnwidth]{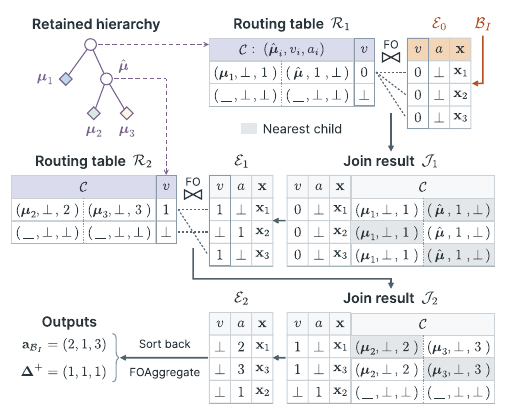}
    \caption{Example of obliviously routing $\mathbf x_1$ to $\mathcal P_2$, $\mathbf x_2$ to $\mathcal P_1$, and $\mathbf x_3$ to $\mathcal P_3$ through level-wise \texttt{FOJoin} using the retained hierarchy in Figure~\ref{fig:sphene-overview}.}
    \label{fig:sphene-routing}
\end{figure}

To support these joins, each internal node has a unique routing ID $v$ ($v\!=\!0$ for the root), while each posting list has a unique leaf ID $a\!\in\![M]$ assigned by \texttt{HierPart}; a child carries exactly one valid ID, with the other ID field set to $\bot$.
A row of the level-$l$ table $\mathcal R_l$ is represented as $(v,\mathcal C)$, where $\mathcal C\!=\![(\hat{\boldsymbol{\mu}}_i,v_i,a_i)]_{i=1}^{k'}$ is the ordered child list, $\hat{\boldsymbol{\mu}}_i$ is the child centroid, and $k'$ is the split fanout.
Since fanout at the terminal refinement level may vary by parent, these lists are padded to that level's maximum fanout so scan length does not reveal the matched parent.
The table also includes a row with parent ID $v\!=\!\bot$ and a same-width dummy child list, allowing already-assigned vectors to pass through later joins.
Figure~\ref{fig:sphene-routing} illustrates how buffered vectors are routed to posting lists; Algorithm~\ref{alg:ObliHierRoute} details the routing procedure.

\begin{figure}[!t]
\begin{ruledalgorithm}{Oblivious hierarchical routing}
\label{alg:ObliHierRoute}
\begin{algorithmic}[1]
\setlength{\itemsep}{0.72pt}

\Statex \textbf{Input:} Routing tables $\mathcal R$; full insertion buffer $\mathcal B_I$

\Statex \textbf{Output:} Buffer assignments $\hspace{-0.5pt}\mathbf a_{\mathcal B_I}\!$ and per-list count deltas $\hspace{-1pt}\boldsymbol\Delta^+\!$

\vspace{0.3\baselineskip}
\FunctionHeading{ObliHierRoute}{$\mathcal R,\mathcal B_I$}

\State\leavevmode\label{line:route:init}%
Initialize $\mathcal E_0$ from $\mathcal B_I$ with route records $(\mathbf x,v=0,a=\bot)$

\For{$l=1,\ldots,|\mathcal R|$}\label{line:route:levels}%
  \State\leavevmode\label{line:route:join}%
  $\mathcal J_l\gets$\Call{FOJoin}{$\mathcal E_{l-1},\mathcal R_l$} on routing ID $v$ \Comment{add list $\mathcal C$}
  
  \ForAll{$(\mathbf x,v,a,\mathcal C)\in\mathcal J_l$}\label{line:route:records}%
    \State\leavevmode\label{line:route:nearest}%
    Obliviously scan $\mathcal C$ for the nearest child's IDs $(v',a')$ 
    \State\leavevmode\label{line:route:advance}%
    Obliviously set $(v,a)\!\gets\!(v',a')$ \textbf{if} $a\!=\!\bot$ \Comment{unfinished}
  \EndFor
  \State\leavevmode\label{line:route:project}%
  Project $\mathcal J_l$ onto $(\mathbf x,v,a)$ to form the next-level $\mathcal E_l$
\EndFor

\State\leavevmode\label{line:route:sort}%
\texttt{FOSort} $\mathcal E_{|\mathcal R|}$ back to buffer order; extract $\mathbf a_{\mathcal B_I}$

\State\leavevmode\label{line:route:counts}%
\texttt{FOAggregate} $\mathbf a_{\mathcal B_I}$ into $\boldsymbol\Delta^+\!\in\!\mathbb{N}^{M};\;$ \Return $(\mathbf a_{\mathcal B_I},\boldsymbol\Delta^+)$

\EndFunctionHeading
\end{algorithmic}
\end{ruledalgorithm}
\end{figure}

\texttt{ObliHierRoute} initializes $\mathcal E_0$ with one route record $(\mathbf x,v\!=\!0,a\!=\!\bot)$ for each buffered vector (Line~\ref{line:route:init}).
At each level, a PK--FK \texttt{FOJoin} attaches child lists from $\mathcal R_l$ by routing ID $v$, followed by a full child-list scan to select the nearest child, with padding at distance $+\infty$ (Lines~\ref{line:route:levels}--\ref{line:route:nearest}).
Oblivious conditional updates retain $(v,a)$ for assigned records while advancing unfinished routes to the selected child; projection prepares the next join (Lines~\ref{line:route:advance}--\ref{line:route:project}).
Finally, \texttt{FOSort} restores buffer order using saved input positions, and \texttt{FOAggregate} computes the $M$ per-list count deltas from aligned assignments (Lines~\ref{line:route:sort}--\ref{line:route:counts}).
This routing follows \texttt{HierPart}'s level-wise nearest-child rule, producing the same assignments under a fixed released hierarchy.

Given the released hierarchy and public buffer size, all records traverse every level with fixed-width child scans ($k$ at each coarse level and the maximum terminal fanout), even after assignment.
FO joins, sorting, and aggregation, together with oblivious conditional moves for child selection and $(v,a)$ updates, make the routing footprint independent of private records.
Assignments and deltas remain private, so \texttt{ObliHierRoute} incurs no additional privacy cost.

\subsubsection{Continual Posting-List Capacity Release}
\label{sec:BMCapacityRelease}
Although the hierarchy and centroids are fixed between reconstructions, posting-list capacities must accommodate new vectors while preserving DP.
Independent releases of updated count vectors would repeatedly charge earlier insertions to the privacy budget.
Hence, we adapt the \emph{Binary Mechanism}~\cite{DBLP:conf/icalp/ChanSS10}, which enables continual DP release of scalar prefix sums by adding Laplace noise to partial sums organized in a binary tree.
For a public horizon $H\!\ge\!1$, each contribution affects at most $\lfloor\hspace{-0.5pt}\log_2 H\hspace{-1.5pt}\rfloor\!\hspace{1pt}+\!\hspace{1.5pt}1$ partial sums, while each prefix combines at most $\max\{1,\lceil\log_2 H\rceil\}$ noisy sums over disjoint intervals.

For posting-list capacity releases, we replace scalar partial sums with $M$-dimensional partial histograms and substitute independent Gaussian noise for Laplace noise.
Since Gaussian noise may lead to under- or overestimation of true counts, the following lemma provides a two-sided bound for capacity release and tail-only posting-list updates.

\begin{lemma}[Dual-Bounded Gaussian Binary Mechanism]
\label{lemma:gauss_bm_upshift}

Under replace-one adjacency (reassigning a record's bin), let $(\mathbf n^{(i)})_{i=1}^{H}$ be the true $M$-bin prefix histograms of a stream over a public horizon $H\!\ge\!1$.
For $\alpha\!>\!1$ and $\rho_{\mathrm{bm}}\!>\!0$, Gaussian BM perturbs each binary-tree partial histogram once with independent noise $\mathcal{N}\!\left(\mathbf0,(\alpha(\lfloor\log_2H\rfloor+1)/\rho_{\mathrm{bm}})I_M\right)$, yielding raw releases $(\tilde{\mathbf n}^{(i)})_{i=1}^{H}$.
For any $\beta_{\mathrm{bm}}\!\in\!(0,1)$, define
\[
\eta^{(i)}=
\sqrt{
2\alpha(\lfloor\log_2H\rfloor+1)\,w(i)\,
\ln(4H/\beta_{\mathrm{bm}})/\rho_{\mathrm{bm}}
}.
\]
The paired releases $(\tilde{\mathbf n}^{(i)}\!-\!\eta^{(i)}\mathbf1_M,\, \tilde{\mathbf n}^{(i)}\!+\!\eta^{(i)}\mathbf1_M)_{i=1}^{H}$ are jointly $(\alpha,\rho_{\mathrm{bm}})$-RDP.
For up to two fixed, noise-independent coordinates $j$, they simultaneously satisfy
\[
\tilde n_j^{(i)}-\eta^{(i)}
\le n_j^{(i)}
\le \tilde n_j^{(i)}+\eta^{(i)},
\qquad \forall i\!\in\![H],
\]
w.p. $\hspace{-1.5pt}\ge\!1\!-\!\beta_{\mathrm{bm}}$.
Here, $\!\hspace{1pt}w(i)\!\hspace{1.5pt}$ counts 1s in the binary form of $i$.
\end{lemma}

\begin{proof}[Proof sketch]
A replacement affects at most $\lfloor\log_2H\rfloor+1$ partial histograms, changing at most two count coordinates by one unit in each.
Concatenating all partial histograms thus gives an $\ell_2$-sensitivity of at most $\sqrt{2(\lfloor\log_2H\rfloor\!+\!1)}$.
By Proposition~\ref{prop:gaussian-rdp}, the Gaussian calibration incurs joint RDP cost at most $\rho_{\mathrm{bm}}$.
Forming the raw prefixes and paired releases is post-processing and does not increase this RDP cost.

At timestamp $i$, prefix noise is the sum of $w(i)$ independent Gaussian perturbations, with per-coordinate variance $\alpha(\lfloor\log_2H\rfloor+1)w(i)/\rho_{\mathrm{bm}}$.
Applying the Gaussian tail bound symmetrically at $\eta^{(i)}$ gives at most $\beta_{\mathrm{bm}}/(4H)$ per tail.
A union bound over both tails, up to two fixed, noise-independent coordinates, and all $H$ timestamps gives the two-sided bound with failure probability at most $\beta_{\mathrm{bm}}$.
\end{proof}

\texttt{BMCapRelease} runs one Gaussian BM per epoch with budgets $(\rho_{\mathrm{bm}},\beta_{\mathrm{bm}})$ and public horizon $H=\mathcal S.h$.
The first input $\boldsymbol\Delta$ supplies base per-list counts from \texttt{HierPart}; later inputs give increments from \texttt{ObliHierRoute}.
Each release updates the true counts and sums the noisy partial histograms covering the current prefix to obtain $\mathcal S.\tilde{\mathbf n}$.
Applying the bound $\mathcal S.\eta_{\mathrm{bm}}$ from Lemma~\ref{lemma:gauss_bm_upshift} as an upward shift to noisy counts with true-count fallback produces the released capacities.
The implementation appears in Appendix~\ref{app:BMCapacityRelease}.

Conditioned on prior releases, a replacement changes at most one BM input in at most two fixed bins.
Lemma~\ref{lemma:gauss_bm_upshift} and the fallback argument in Theorem~\ref{thm:StaticPrivacy}'s proof bound per-epoch order-$\alpha$ Gaussian RDP cost by $\rho_{\mathrm{bm}}$ and additional privacy-failure probability by $\beta_{\mathrm{bm}}$ for the capacity release and tail-only updates jointly.
Together with the real-before-dummy order, the true-count fallbacks ensure that capacities never fall below true counts and retained heads contain only real records.
With prior outputs fixed, remaining accesses depend only on public parameters and released count bounds.

For a public horizon $H$, each release has expected per-list padding $O\bigl(1+\log(2H)\sqrt{\alpha\ln(4H/\beta_{\mathrm{bm}})/\rho_{\mathrm{bm}}}\bigr)$.

\subsubsection{Sparse Reconstruction and Lifetime Budget Allocation}
\label{sec:BufferedSparseReconstruction}

\texttt{Rebuild} combines all the buffered and indexed records, compacts them to retain exactly $\tau B_I$ real vectors, and calls \texttt{HierPart} to repartition them while persisting the released hierarchy in routing tables $\mathcal R$.
The remaining steps follow Section~\ref{sec:HierarchicalPartition}, except that $\mathcal S.t$ is set to $1$ for the new epoch and \texttt{BMCapRelease} replaces the final one-shot capacity release; the posting lists are rematerialized, the auxiliary index is rebuilt, and then $\mathcal B_I$ is cleared.

The power-of-two schedule triggers at most $E_{\mathrm{max}}\!=\!\Theta(\log(2\!+\!N_{\mathrm{max}}/B_I))$ reconstructions.
Algorithm~\ref{alg:DynamicInsertion} assigns $(\rho/2,3\beta/4)$ to reconstruction and $(\rho/2,\beta/4)$ to BM, equally across epochs (Lines~\ref{line:insert:clock}--\ref{line:insert:budgets}).
For fixed hierarchy parameters, each rebuild receives $2/(3E_{\mathrm{max}})$ of the static-partition RDP budget, scaling Gaussian standard deviations by $\sqrt{3E_{\mathrm{max}}/2}\!=\!\Theta(\sqrt{\log(2\!+\!N_{\mathrm{max}}/B_I)})$.
Per-slot reconstruction with the same lifetime budget split uniformly instead inflates this scale by $\Theta(\sqrt{N_{\mathrm{max}}/B_I})$.
Sparse rebuilding refreshes geometry with polylogarithmic noise inflation.

For BM padding, let $\alpha\!=\!\Theta(\log N_{\mathrm{max}})$, $\rho\!=\!\Theta(1)$, and $\beta\!=\!\Theta(N_{\mathrm{max}}^{-c})$ for fixed $c\!>\!1$.
Equal allocation across $E_{\mathrm{max}}\!=\!O(\log N_{\mathrm{max}})$ epochs gives $1/\rho_{\mathrm{bm}}\!=\!O(\log N_{\mathrm{max}})$ and $1/\beta_{\mathrm{bm}}\!=\!O(N_{\mathrm{max}}^{c}\log N_{\mathrm{max}})$.
The BM horizon $H=\mathcal S.h$ is $O(N_{\mathrm{max}})$, so $\log(2H)$ and $\ln(4H/\beta_{\mathrm{bm}})$ are $O(\log N_{\mathrm{max}})$.
Applying the per-release padding bound in Section~\ref{sec:BMCapacityRelease} yields $O(\log^{5/2}N_{\mathrm{max}})$ expected padding per list.
We therefore require $\theta_{\mathrm{post}}\!=\!\Omega(\log^{5/2}N_{\mathrm{max}})$ to keep this padding within a constant fraction of the target posting-list size.

Adaptive RDP composition over epochs bounds the lifetime order-$\alpha$ Gaussian RDP cost of continual insertion by $E_{\mathrm{max}}(\rho_{\mathrm{rb}}\!+\!\rho_{\mathrm{bm}})\!=\!\rho$, while a union bound limits the additional privacy-failure probability to $E_{\mathrm{max}}(\beta_{\mathrm{rb}}\!+\!\beta_{\mathrm{bm}})\!=\!\beta$.

\subsubsection{Trade-off Analysis}
\label{sec:TradeoffAnalysis}
We now examine the inherent insertion--query trade-off of the continual-insertion design.
For simplicity, we omit the cost of the auxiliary index $G$, as its sparse rebuilds involve only centroids and its lookup cost is assumed small relative to posting-list scans.
For an indexed state with $N\!\le\!N_{\mathrm{max}}$ vectors, we treat $d$ and $K$ as constants and assume an approximately balanced hierarchy with controlled coarse and terminal split fanouts and average posting-list size $\Theta(\theta_{\mathrm{post}})$, implying $\Theta(N/\theta_{\mathrm{post}})$ lists.

Each incoming vector passes at most once through \texttt{ObliHierRoute} and participates in later reconstructions.
At non-reconstruction slots, routing a full buffer costs $\tilde O(B_I\!+\!N/\theta_{\mathrm{post}})$.
\texttt{FOCompact} and \texttt{ObliMaterialize} process only the buffered vectors and posting-list tails, with each old tail having an expected length $O(\log^{5/2}N_{\mathrm{max}})$ by the preceding BM padding analysis and the count lower bound used for retained heads (Algorithm~\ref{alg:DynamicInsertion}, Line~\ref{line:insert:lower}).
Including buffered vectors and newly released padding gives $O\bigl(B_I+(N/\theta_{\mathrm{post}})\log^{5/2}\!N_{\mathrm{max}}\bigr)$ records in expectation.
With $\tilde O(N/\theta_{\mathrm{post}})$ BM work, the expected full-buffer maintenance cost is $\tilde O(B_I\!+\!N/\theta_{\mathrm{post}})$, amortized over $B_I$ insertions.

Reconstructions at power-of-two slots additionally contribute $\tilde O(NkT)$ total expected work over $N$ insertions.
Together, these bounds yield an expected amortized insertion cost per vector of $\tilde O\bigl(1\!+\!N/(\theta_{\mathrm{post}}B_I)\!+\!kT\bigr)$.
On the query side, assuming probed lists have expected released capacity $O(\theta_{\mathrm{post}})$, scanning the insertion buffer and $n_{\mathrm{probe}}$ posting lists incurs an expected cost of $\tilde O(B_I\!+\!n_{\mathrm{probe}}\theta_{\mathrm{post}})$.

For constant $n_{\mathrm{probe}}$, larger $B_I$ and $\theta_{\mathrm{post}}$ reduce expected amortized insertion cost but increase expected query cost.
Since $N\!\le\!N_{\mathrm{max}}$, setting both $B_I$ and $\theta_{\mathrm{post}}$ to $\Theta(N_{\mathrm{max}}^{1/3})$ balances the worst-case buffer- and list-size terms over the supported lifetime.
Notably, $\theta_{\mathrm{post}}$ must also satisfy the earlier requirement for constant-factor padding overhead.
This gives $\tilde O(N_{\mathrm{max}}^{1/3}+kT)$ expected amortized insertion cost and $\tilde O(N_{\mathrm{max}}^{1/3})$ expected query cost.
In practice, $n_{\mathrm{probe}}$ needed for a target recall is not fixed but depends on data geometry and index state, motivating our empirical trade-off study.

\subsection{Deletions and Updates}
\label{sec:DynamicUpdates}
We now extend the insertion-only design to a fully dynamic setting.
Unlike in key-value (KV) stores, where deletions and updates target records through indexed keys, these operations in ANN indexes are specified by vector IDs not indexed by the search structure, making target vectors hard to locate.
A simple solution is to maintain an oblivious ID-to-vector map to recover vectors for routing, yet this incurs high lookup and maintenance overhead alongside redundant storage.
We instead adopt a common lazy-deletion strategy in dynamic ANN indexes, such as FreshDiskANN~\cite{DBLP:journals/corr/abs-2105-09613} and OdinANN~\cite{DBLP:conf/fast/GuoL26}, using an initially empty history buffer $\mathcal{B}_H$ of fixed public capacity $B_H$ under oblivious maintenance.
Updates then combine this strategy with continual insertion.

To support version resolution for these new operations, we add a version field to the vector representation.
Each dynamic write (including insertion) is assigned a fresh, globally increasing version $\mathsf{ver}$; if the write introduces a vector $\mathbf{x}_i$, that version is stored with it as $\mathsf{ver}_i$.
Importantly, this addition leaves construction and insertion logic unchanged.

\smallskip
\noindent\textbf{Deletion Procedure.}
Each deletion appends a tombstone to the history buffer $\mathcal B_H$; when it fills, \texttt{HistoryFold} jointly resolves versions across both buffers and all posting lists.
Oblivious sorting by increasing ID and decreasing version (with vectors first on ties) supports a fixed scan that marks all stale vectors as padding.
Sorting back by saved positions restores the layout, after which $\mathcal B_H$ is cleared.
If a base index exists, surviving per-list counts $\mathbf n'$ give $\boldsymbol\Delta^-\!\hspace{-0.5pt}=\!\mathbf n'\!\hspace{2pt}-\mathcal S.\mathbf n$, and we advance $\mathcal S.t$ and call \texttt{BMCapRelease} to update counts and release capacities even when $\boldsymbol\Delta^-\!=\!\mathbf0$.
Each posting list is obliviously compacted and resized to its released capacity.

Deletions access neither $G$ nor $\mathcal R$ and do not advance $\tau$.
Consumed $\mathcal B_I$ slots are not reused until the buffer is cleared.
Padding from stale vectors follows existing oblivious processing but contributes zero to routing counts and reconstruction statistics.
\texttt{Rebuild} includes $\mathcal B_H$ in version resolution, compacts to the public live count given by operation types, and clears both buffers.
ANN search jointly resolves probed posting lists and both buffers before top-$K$ selection.
Query-time resolution leaves persistent posting lists, buffers, true counts, and BM state unchanged.
Conditioned on prior releases and public parameters, all accesses are oblivious; deletion incurs privacy cost only through \texttt{BMCapRelease}.

\smallskip
\noindent\textbf{BM Adjustments.}
To cover these releases within the epoch BM budget, we instead fix the public horizon at epoch start to a sufficient $O(N_{\mathrm{max}})$ bound on the release count
\[
\mathcal S.h\gets
2^{\lfloor\log_2\tau\rfloor}
+\bigl\lceil 2^{\lfloor\log_2\tau\rfloor+1}B_I/B_H\bigr\rceil.
\]
The terms cover the initial release, remaining insertion slots, and deletion releases, even if all existing and incoming vectors are deleted before the next reconstruction.
Moreover, under replace-one write adjacency, BM input streams can differ at up to two timestamps: insertion and later deletion.
The Gaussian RDP bound at most doubles under the prior variance, so we scale the Gaussian standard deviation and two-sided bound in \texttt{BMCapRelease} by a factor of $\sqrt2$.

\smallskip
\noindent\textbf{Updates.}
An update atomically deletes its target and inserts the replacement, both with the same version.
It still counts toward $N_{\mathrm{max}}$ and insertion slots but leaves the live count unchanged.
Neighboring updates may differ in both target ID and replacement vector, inducing at most two record substitutions.
Reconstruction uses joint count sensitivity $2\sqrt2$ and sum sensitivity $4C$, while BM uses twice the deletion setting's Gaussian standard deviation.
For up to four affected coordinates, we recompute the one-shot shift and BM bound from the new variances to meet per-tail failure limits $\beta_{\mathrm{cap}}/4$ and $\beta_{\mathrm{bm}}/(8\mathcal S.h)$, respectively.
Both bounds are increased by $1$ to cover per-coordinate count differences of up to two.

\smallskip
For any $\delta_{\mathrm{rdp}}\!\in\!(0,1\!-\!\beta)$, set $\eps=\rho+\ln(1/\delta_{\mathrm{rdp}})/(\alpha-1)$.

\begin{theorem}
\label{thm:DynamicPrivacy}
Under replace-one write adjacency with a fixed operation-type sequence, fully dynamic \mapname is an $(\eps,\delta_{\mathrm{rdp}}\!+\!\beta)$-DP ANN index and satisfies $(\eps,\delta_{\mathrm{rdp}}\!+\!\beta)$-DO over valid sequences with at most $N_{\mathrm{max}}$ inserted or replacement vectors.
Each released capacity upper-bounds the corresponding real-vector count for every noise realization.
\end{theorem}

The complete proof in Appendix~\ref{app:DynamicPrivacy} follows the framework of Theorem~\ref{thm:StaticPrivacy}, with dynamic sensitivity analysis and joint fallback accounting for capacities and tail boundaries.

\subsection{Batch Operations}
\label{sec:BatchOperations}
Neighboring executions share public batch sizes and boundaries and differ in at most one write.
Insertion batches group buffered and incoming vectors into complete logical slots, leaving the rest in $\mathcal B_I$.
A scheduled rebuild is deferred when the public live count falls below a fixed threshold at most $B_I$; the old index and BM epoch are cleared; live vectors stay buffered until a later full buffer permits reconstruction, while $\tau$ and budgets remain unchanged.
Spent budgets are not reused.
When due and not deferred, \texttt{Rebuild} adds completed slots to the index, pooling unused reconstruction and BM budgets from crossed or deferred reconstruction slots.
When no rebuild is scheduled, completed slots are jointly routed and rematerialized with one aggregate BM input and one capacity release.
Deletion batches append tombstones if they fit in $\mathcal B_H$; otherwise, one \texttt{HistoryFold} processes all stored and incoming tombstones.
Update batches combine these procedures, staging replacements and their same-version tombstones before version resolution.

For query batches, pending versions are resolved once over the union of posting lists probed by all queries and both buffers.
Each query computes distances and performs oblivious top-$K$ selection over its own probed lists and $\mathcal B_I$.
Public batch scheduling and aggregated budget accounting preserve the preceding joint DP and DO guarantees.

\section{Evaluation}
\label{sec:evaluation}
We evaluate \mapname in SGX through comparative experiments and parameter analysis.
Three questions guide our evaluation:
(1) Can static \mapname provide practical ANN indexing and search under its DP and DO guarantees?
(2) How efficiently does dynamic \mapname support continual writes and queries?
(3) How do privacy and index parameters shape recall--latency and write--search trade-offs?

\begin{table}[!b]
\centering
\caption{Summary of public vector datasets.}
\label{tab:Datasets}
\small
\renewcommand{\arraystretch}{1.1}
\setlength{\tabcolsep}{2.5pt}
\begin{tabular*}{\columnwidth}{@{\extracolsep{\fill}}lrrrlc@{}}
\toprule
Dataset & Vectors & $d$ & Queries & Type & Distance \\
\midrule
LAION-100K~\cite{DBLP:conf/osdi/ZhuPZP25}
  & 100,000 & 512 & 1,000 & Image & Cos \\
MSong~\cite{NNSBenchmarkDatasets}
  & 992,272 & 420 & 200 & Audio & $L_2$ \\
SIFT1M~\cite{DBLP:journals/pami/JegouDS11}
  & 1,000,000 & 128 & 10,000 & Image & $L_2$ \\
GloVe-100~\cite{DBLP:conf/emnlp/PenningtonSM14}
  & 1,183,514 & 100 & 10,000 & Text & Cos \\
GIST1M~\cite{DBLP:journals/pami/JegouDS11}
  & 1,000,000 & 960 & 1,000 & Image & $L_2$ \\
TripClick~\cite{DBLP:conf/sigir/RekabsazLSBE21}
  & 1,523,871 & 768 & 1,175 & Text & Cos \\
SPACEV10M~\cite{SPACEV1B}
  & 10,000,000 & 100 & 29,316 & Text & $L_2$ \\
DEEP30M~\cite{DBLP:conf/cvpr/YandexL16}
  & 30,000,000 & 96 & 10,000 & Image & $L_2$ \\
\bottomrule
\end{tabular*}
\end{table}

\subsection{Experimental Setup}

\begin{table*}[t]
\centering
\caption{Comparison of static ANN indexes across eight datasets.}
\label{tab:StaticComparison}
\footnotesize
\setlength{\tabcolsep}{0pt}
\renewcommand{\arraystretch}{1.04}
\setlength{\heavyrulewidth}{0.65pt}
\setlength{\lightrulewidth}{0.35pt}
\setlength{\arrayrulewidth}{0.3pt}
\sisetup{
  mode=text,
  detect-weight=true,
  group-digits=none,
  table-alignment-mode=format,
  table-number-alignment=center,
  table-text-alignment=center
}

\begin{minipage}[t]{0.49\textwidth}
\centering
{\small\bfseries\strut
A. Mean search latency / ms; Recall@10 target 0.90\par}
\vspace{1.5pt}
\begin{tabular}{@{}l@{\hspace{4pt}}
  >{\raggedleft\arraybackslash}p{36pt}@{\hspace{2pt}}
  >{\raggedleft\arraybackslash}p{36pt}@{\hspace{2pt}}
  >{\raggedleft\arraybackslash}p{36pt}@{\hspace{9pt}}
  !{\vline}@{\hspace{3pt}}
  >{\raggedleft\arraybackslash}p{32pt}@{\hspace{2pt}}
  >{\raggedleft\arraybackslash}p{36pt}@{}}
\toprule
Dataset & {\mapname\unskip} & BiSON & MESS & HNSW & SPANN \\
\midrule
LAION-100K & \bfseries 2.86 & 125.92 & 22.58 & 0.24 & 0.37 \\
MSong & \bfseries 35.78 & 1665.79 & 167.60 & 0.25 & 0.34 \\
SIFT1M & \bfseries 0.74 & 150.02 & 29.61 & 0.19 & 0.32 \\
GloVe-100 & \bfseries 5.50 & 480.18 & 271.50 & 2.09 & 2.39 \\
GIST1M & \bfseries 102.10 & 4554.37 & 562.14 & 2.37 & 2.90 \\
TripClick & \bfseries 65.94 & 3634.56 & 661.24 & 1.09 & 1.57 \\
\noalign{\vskip 1pt}
\hdashline[2pt/2pt]
\noalign{\vskip 2pt}
SPACEV10M & \bfseries 16.57 & 1743.18
  & \makebox[36pt][c]{\textemdash} & 17.37 & 7.19 \\
DEEP30M & \bfseries 16.21 & 2061.32
  & \makebox[36pt][c]{\textemdash} & 17.57 & 8.87 \\
\bottomrule
\end{tabular}
\end{minipage}%
\hfill
\begin{minipage}[t]{0.49\textwidth}
\centering
{\small\bfseries\strut
B. Mean search latency / ms; Recall@10 target 0.95\par}
\vspace{1.5pt}
\begin{tabular}{@{}l@{\hspace{4pt}}
  >{\raggedleft\arraybackslash}p{36pt}@{\hspace{2pt}}
  >{\raggedleft\arraybackslash}p{36pt}@{\hspace{2pt}}
  >{\raggedleft\arraybackslash}p{36pt}@{\hspace{9pt}}
  !{\vline}@{\hspace{3pt}}
  >{\raggedleft\arraybackslash}p{32pt}@{\hspace{2pt}}
  >{\raggedleft\arraybackslash}p{36pt}@{}}
\toprule
Dataset & {\mapname\unskip} & BiSON & MESS & HNSW & SPANN \\
\midrule
LAION-100K & \bfseries 4.21 & 335.02 & 40.14 & 0.35 & 0.59 \\
MSong & \bfseries 60.72 & 2864.05 & 230.46 & 0.36 & 0.49 \\
SIFT1M & \bfseries 1.20 & 187.49 & 47.81 & 0.28 & 0.44 \\
GloVe-100 & \bfseries 10.96 & 1215.44 & 445.44 & 5.10 & 5.02 \\
GIST1M & \bfseries 151.61 & 8410.79 & 807.33 & 4.05 & 5.54 \\
TripClick & \bfseries 100.92 & 7986.98 & 990.37 & 1.74 & 3.11 \\
\noalign{\vskip 1pt}
\hdashline[2pt/2pt]
\noalign{\vskip 2pt}
SPACEV10M & \bfseries 37.26 & 2608.71
  & \makebox[36pt][c]{\textemdash} & 49.54 & 21.16 \\
DEEP30M & \bfseries 30.96 & 6414.20
  & \makebox[36pt][c]{\textemdash} & 32.18 & 17.76 \\
\bottomrule
\end{tabular}
\end{minipage}

\par\vspace{6pt}

\begin{minipage}[t]{0.49\textwidth}
\centering
{\small\bfseries\strut C. Construction time / min\par}
\vspace{1.5pt}
\begin{tabular}{@{}l@{\hspace{4pt}}
  >{\raggedleft\arraybackslash}p{36pt}@{\hspace{2pt}}
  >{\raggedleft\arraybackslash}p{36pt}@{\hspace{2pt}}
  >{\raggedleft\arraybackslash}p{36pt}@{\hspace{9pt}}
  !{\vline}@{\hspace{3pt}}
  >{\raggedleft\arraybackslash}p{32pt}@{\hspace{2pt}}
  >{\raggedleft\arraybackslash}p{36pt}@{}}
\toprule
Dataset & {\mapname\unskip} & BiSON & MESS & HNSW & SPANN \\
\midrule
LAION-100K & \bfseries 0.24 & 10.45 & 45.32 & 4.87 & 7.54 \\
MSong & \bfseries 2.02 & 77.91 & 647.60 & 29.20 & 36.36 \\
SIFT1M & \bfseries 0.20 & 152.13 & 727.19 & 24.06 & 41.19 \\
GloVe-100 & \bfseries 0.56 & 97.80 & 1549.94 & 42.32 & 70.85 \\
GIST1M & \bfseries 5.05 & 280.89 & 940.31 & 59.84 & 132.21 \\
TripClick & \bfseries 4.44 & 226.12 & 2906.36 & 149.24 & 506.84 \\
\noalign{\vskip 1pt}
\hdashline[2pt/2pt]
\noalign{\vskip 2pt}
SPACEV10M & \bfseries 7.37 & 2629.58
  & \makebox[36pt][c]{\textemdash} & 198.41 & 807.90 \\
DEEP30M & \bfseries 57.10 & 2859.40
  & \makebox[36pt][c]{\textemdash} & 469.12 & 1262.93 \\
\bottomrule
\end{tabular}
\end{minipage}%
\hfill
\begin{minipage}[t]{0.49\textwidth}
\centering
{\small\bfseries\strut D. Index space / GiB\par}
\vspace{1.5pt}
\begin{tabular}{@{}l@{\hspace{4pt}}
  >{\raggedleft\arraybackslash}p{36pt}@{\hspace{2pt}}
  >{\raggedleft\arraybackslash}p{36pt}@{\hspace{2pt}}
  >{\raggedleft\arraybackslash}p{36pt}@{\hspace{9pt}}
  !{\vline}@{\hspace{3pt}}
  >{\raggedleft\arraybackslash}p{32pt}@{\hspace{2pt}}
  >{\raggedleft\arraybackslash}p{36pt}@{}}
\toprule
Dataset & {\mapname\unskip} & BiSON & MESS & HNSW & SPANN \\
\midrule
LAION-100K & \bfseries 0.20 & 2.00 & 0.83 & 0.21 & 0.89 \\
MSong & \bfseries 1.65 & 13.24 & 7.70 & 1.75 & 6.94 \\
SIFT1M & \bfseries 0.13 & 4.07 & 6.31 & 0.32 & 1.13 \\
GloVe-100 & \bfseries 0.48 & 11.29 & 7.77 & 0.68 & 3.22 \\
GIST1M & \bfseries 3.83 & 25.97 & 9.79 & 3.78 & 10.95 \\
TripClick & \bfseries 4.67 & 42.75 & 22.53 & 4.67 & 25.57 \\
\noalign{\vskip 1pt}
\hdashline[2pt/2pt]
\noalign{\vskip 2pt}
SPACEV10M & \bfseries 1.32 & 61.93
  & \makebox[36pt][c]{\textemdash} & 2.97 & 9.88 \\
DEEP30M & \bfseries 12.47 & 177.41
  & \makebox[36pt][c]{\textemdash} & 16.88 & 76.36 \\
\bottomrule
\end{tabular}
\end{minipage}
\end{table*}

\noindent\textbf{Environment.}
We use Intel SGX v2 on an Ubuntu~20.04 server with two Intel Xeon Gold~6354 processors (3.0\,GHz).
All C++20 implementations run single-threaded in Docker containers capped at 256\,GiB RAM, with a 32\,GiB SGX heap limit.
Here, untrusted storage is backed by host RAM.
Although evaluated on SGX, \mapname is TEE-agnostic.
Materials for reproducing our experiments are available.

\smallskip
\noindent\textbf{Datasets and Workloads.}
Table~\ref{tab:Datasets} lists the image, audio, and text vector datasets used in our evaluation.
Experiments on static ANN indexes cover all eight datasets, while those on dynamic indexes use only the first four, each with roughly $10^6$ vectors or fewer, to keep baseline runtimes manageable.

For dynamic indexes, we generate \textit{From Scratch (FS)} and \textit{Sliding Window (SW)} workloads from each of the first four datasets listed in Table~\ref{tab:Datasets}.
FS, adapted from Big ANN Benchmarks~\cite{DBLP:conf/nips/SimhadriADBILWL25}, starts empty and runs five rounds.
Each round first inserts a skewed batch from each of 32 k-means groups, then deletes a random fraction (50\%--90\%) of each group's live vectors in FIFO order, with one deletion batch per group.
SW, adapted from Greator~\cite{DBLP:journals/pvldb/YuLGXLZSZLY25}, preloads 95\% of the dataset and runs for 50 rounds, each deleting 0.1\% of the original dataset in FIFO order before inserting the same number of new vectors.
We run the same 1,000 queries (200 for MSong) after each FS write batch or SW replacement round, using ground truth for the current live set.

\smallskip
\noindent\textbf{Baselines.}
We adapt upstream open-source code to SGX for the following static and dynamic ANN baselines:

\vspace{1.5pt}
\textit{Non-oblivious ANN indexes.}
These include HNSW~\cite{DBLP:journals/pami/MalkovY20}, SPANN~\cite{DBLP:conf/nips/ChenZWLLLYW21}, SPFresh~\cite{DBLP:conf/sosp/XuLLXCZLYYYCY23}, FreshDiskANN~\cite{DBLP:journals/corr/abs-2105-09613}, as well as Greator~\cite{DBLP:journals/pvldb/YuLGXLZSZLY25}.
We use Greator only for dynamic SW workloads, matching its design focus on small-batch updates.

\textit{ANN indexes with access pattern protection.}
We use both BiSON~\cite{DBLP:conf/eurosp/DasRCG26}, an ORAM-protected DiskANN~\cite{NEURIPS2019_09853c7f} index, and MESS~\cite{DBLP:journals/corr/abs-2607-28999}, a multi-graph HNSW index over perturbed binary embeddings.
We move their client-side logic into SGX, accessing untrusted storage via local OCALLs.
To align with our threat model, BiSON's in-SGX query logic is made FO.
Our BiSON extension supports insertion and lazy deletion based on FreshDiskANN.
For tractable evaluation, BiSON's construction and dynamic writes omit internal FO but include ORAM costs, giving optimistic costs in its favor.

\vspace{1.5pt}
We exclude Compass~\cite{DBLP:conf/osdi/ZhuPZP25} because BiSON substantially outperforms it in end-to-end latency~\cite{DBLP:conf/eurosp/DasRCG26}.
Onyx~\cite{DBLP:journals/corr/abs-2604-20401} and PP-AkNN~\cite{DBLP:journals/popets/BoldyrevaT21} are omitted, as their source code is not publicly available.
Hoss~\cite{DBLP:journals/corr/abs-2609-04522} requires GPU--CPU TEEs with private GPU memory, ruling it out in our CPU-only SGX setting.

\smallskip
\noindent\textbf{Default Settings.}
For each public $L_2$ dataset, we divide all vectors by its maximum norm, then clip to the shared bound $C\!=\!1$.
Unless noted, \mapname uses $k\!=\!32$ and $T\!=\!4$.
The static variant uses $\theta_{\mathrm{lloyd}}\!=\!2^{12}$ and $\theta_{\mathrm{post}}\!=\!2^9$.
The dynamic variant uses $\theta_{\mathrm{lloyd}}\!=\!2^{14}$, $\theta_{\mathrm{post}}\!=\!2^{13}$, and $B_I\!=\!B_H\!=\!2^{13}$.
We set $\eps\!=\!4$ and $\delta\!=\!1/(2N^{1.2})\!\ll\!1/N$ (hence $\delta\!<\!2^{-20}$ for $N\!\ge\!10^5$), using $N_{\mathrm{max}}$ for dynamic workloads.
With $\beta\!=\!0.2\delta$ and $\delta_{\mathrm{rdp}}\!=\!0.8\delta$, we minimize $\alpha/\rho$ over $\alpha\in\{2,\ldots,128\}$ with $\rho>0$ from RDP conversion.
All baselines use upstream or performance-tuned construction and search parameters.

\subsection{Static ANN Performance}
\label{sec:StaticComparison}

\begin{table*}[htbp]
\centering
\caption{Comparison of dynamic ANN indexes across four datasets (eight workloads).}
\label{tab:DynamicComparison}
\footnotesize
\setlength{\tabcolsep}{1.5pt}
\renewcommand{\arraystretch}{1.04}
\setlength{\heavyrulewidth}{0.65pt}
\setlength{\lightrulewidth}{0.35pt}
\setlength{\arrayrulewidth}{0.3pt}
\sisetup{mode=text,detect-weight=true,group-digits=none,
  table-alignment-mode=format,table-number-alignment=center,table-text-alignment=center}
\makeatletter
\newcommand{\DynamicDataset}[1]{%
  \begingroup
  \setbox0=\hbox{\shortstack[c]{#1}}%
  \edef\DynamicRaise{\the\dimexpr(\dp0-\ht0)/2-\dp\@arstrutbox\relax}%
  \raisebox{\DynamicRaise}[0pt][0pt]{\box0}%
  \endgroup}
\makeatother
\begin{minipage}[t]{0.49\textwidth}
\centering
{\small\bfseries\strut A. Mean search latency / ms\par}
\vspace{1.5pt}
\footnotesize
\begin{tabular*}{\linewidth}{@{\extracolsep{\fill}}cl
 r
 r
 r
 @{\hspace{3pt}}!{\vrule width 0.3pt}@{\hspace{3pt}\extracolsep{\fill}}
 r
 r
 r
 r@{}}
\toprule
\multicolumn{2}{c}{Workload} & {\mapname\unskip} & {BiSON} & {MESS} & {HNSW} & {FDANN} & {SPFresh} & {Greator} \\
\midrule
\DynamicDataset{LAION-\\100K} & FS & \bfseries 1.61 & 126.62 & 46.49 & 0.42 & 0.59 & 3.86 & \makebox[24.5pt][c]{\textemdash} \\
 & SW & \bfseries 3.38 & 159.95 & 38.43 & 0.58 & 0.79 & 0.95 & 0.57 \\
\addlinespace[2pt]
\DynamicDataset{MSong} & FS & \bfseries 6.31 & 895.35 & 164.36 & 0.28 & 0.73 & 2.47 & \makebox[24.5pt][c]{\textemdash} \\
 & SW & \bfseries 26.46 & 1547.72 & 258.67 & 0.30 & 0.85 & 0.67 & 1.72 \\
\addlinespace[2pt]
\DynamicDataset{SIFT1M} & FS & \bfseries 1.37 & 163.68 & 52.64 & 0.23 & 0.17 & 1.78 & \makebox[24.5pt][c]{\textemdash} \\
 & SW & \bfseries 3.96 & 179.35 & 34.97 & 0.28 & 0.36 & 1.14 & 0.20 \\
\addlinespace[2pt]
\DynamicDataset{GloVe-\\100} & FS & \bfseries 2.42 & 344.65 & 342.17 & 3.06 & 1.65 & 8.58 & \makebox[24.5pt][c]{\textemdash} \\
 & SW & \bfseries 6.77 & 578.51 & 283.19 & 4.07 & 2.65 & 8.21 & 2.27 \\
\bottomrule
\end{tabular*}
\end{minipage}%
\hfill
\begin{minipage}[t]{0.49\textwidth}
\centering
{\small\bfseries\strut B. Amortized write cost / (ms/write)\par}
\vspace{1.5pt}
\footnotesize
\begin{tabular*}{\linewidth}{@{\extracolsep{\fill}}cl
 r
 r
 r
 @{\hspace{3pt}}!{\vrule width 0.3pt}@{\hspace{3pt}\extracolsep{\fill}}
 r
 r
 r
 r@{}}
\toprule
\multicolumn{2}{c}{Workload} & {\mapname\unskip} & {BiSON} & {MESS} & {HNSW} & {FDANN} & {SPFresh} & {Greator} \\
\midrule
\DynamicDataset{LAION-\\100K} & FS & \bfseries 0.11 & \smash{$>\!10^{4}$} & 14.93 & 3.36 & 14.14 & 2.89 & \makebox[24.5pt][c]{\textemdash} \\
 & SW & \bfseries 0.24 & \smash{$>\!10^{4}$} & 20.30 & 7.09 & 57.70 & 0.87 & 1.49 \\
\addlinespace[2pt]
\DynamicDataset{MSong} & FS & \bfseries 0.41 & \smash{$>\!10^{4}$} & 20.87 & 0.83 & 25.69 & 4.19 & \makebox[24.5pt][c]{\textemdash} \\
 & SW & \bfseries 1.49 & \smash{$>\!10^{4}$} & 32.17 & 1.31 & 22.67 & 0.40 & 1.30 \\
\addlinespace[2pt]
\DynamicDataset{SIFT1M} & FS & \bfseries 0.03 & \smash{$>\!10^{4}$} & 22.70 & 1.83 & 5.29 & 3.30 & \makebox[24.5pt][c]{\textemdash} \\
 & SW & \bfseries 0.14 & \smash{$>\!10^{4}$} & 23.03 & 2.59 & 11.95 & 0.61 & 1.29 \\
\addlinespace[2pt]
\DynamicDataset{GloVe-\\100} & FS & \bfseries 0.06 & \smash{$>\!10^{4}$} & 30.86 & 2.97 & 7.85 & 8.34 & \makebox[24.5pt][c]{\textemdash} \\
 & SW & \bfseries 0.69 & \smash{$>\!10^{4}$} & 36.97 & 4.26 & 18.71 & 1.92 & 1.50 \\
\bottomrule
\end{tabular*}
\end{minipage}
\end{table*}

Table~\ref{tab:StaticComparison} compares five ANN indexes. Throughout, average ratios are arithmetic means across settings.
Minima among \mapname, BiSON, and MESS are bold in static and dynamic comparisons.
BiSON always stores its server-side ORAM in the untrusted storage, whereas the other indexes reside in the TEE on the six smaller datasets.
On SPACEV10M and DEEP30M, \mapname, HNSW, and SPANN instead use untrusted host RAM for main index data to evaluate construction and search with block I/O.
MESS is omitted on these two datasets, as construction is estimated to take weeks.
For each recall target, we report the lowest measured mean search latency among tested configurations meeting it, always using BiSON's user-perceived latency.

Across the evaluated datasets at Recall@10 targets of 0.90 and 0.95, \mapname is 44.0--207.2$\times$ (94.9$\times$ on average) faster than BiSON and 3.8--49.4$\times$ (18.9$\times$ on average) faster than MESS.
It effectively avoids BiSON's ORAM-protected graph retrieval and MESS's repeated perturbed-code graph searches.
Notably, MESS lacks internal FO, and its reported perturbation settings yield a much larger worst-case record-level privacy bound $\eps$.
HNSW and SPANN generally achieve lower latency but expose data-dependent access patterns.

On higher-dimensional datasets, \mapname tends to show smaller speedups over BiSON and MESS and larger slowdowns relative to non-oblivious HNSW and SPANN.
Higher dimensions raise per-vector distance computation costs during full oblivious scans of selected padded lists.
Less representative centroids~\cite{DBLP:journals/tbd/DouzeGDJSMLHJ26} and greater aggregate DP noise at a fixed budget may require more list probes to maintain recall~\cite{DBLP:conf/nips/SunSDGK23}, adding scans and oblivious processing.

On average, \mapname builds indexes 191.4$\times$ faster than BiSON and uses 8.1\% of its index space.
For MESS, the corresponding figures are 1292.3$\times$ and 18.9\%.
\mapname also builds faster than HNSW and SPANN, with mostly smaller or comparable indexes.
Together, these results support a practical static ANN design with DP and DO guarantees.

\subsection{Dynamic ANN Performance}
\label{sec:DynamicComparison}
Table~\ref{tab:DynamicComparison} compares mean search latency and amortized write cost across eight FS/SW workloads (FDANN denotes FreshDiskANN).
Search parameters are tuned at every checkpoint to meet a Recall@10 target of 0.90, and latency is averaged across the workload.
Write costs include deferred maintenance and are amortized over online insertions and deletions.
For BiSON, we measure non-oblivious graph computation for all writes and extrapolate ORAM costs by executing and timing protected ORAM operations for selected writes, conservatively reporting $>10^4$\,ms/write.

For search, \mapname achieves speedups of 78.6--142.4$\times$ (average 120.6$\times$) over BiSON on FS and 45.3--85.5$\times$ (average 59.1$\times$) on SW.
Compared with MESS, \mapname is 26.0--141.4$\times$ (average 58.7$\times$) faster on FS and 8.8--41.8$\times$ (average 18.0$\times$) on SW.
While non-oblivious baselines remain faster overall, the relative latency gap to \mapname narrows on most datasets compared to the static setting.

For writes, \mapname is at least three orders of magnitude faster than BiSON and tens to hundreds of times faster than MESS on FS and SW.
It also incurs lower amortized write costs than non-oblivious baselines on most workloads, owing to batched maintenance and reuse of released geometry.
Overall, \mapname supports efficient continual writes and high-recall search under DP and DO guarantees.

\subsection{Parameter Analysis}
\label{sec:ParameterStudy}
\begin{figure*}[htbp]
\centering
\includegraphics[width=\textwidth]{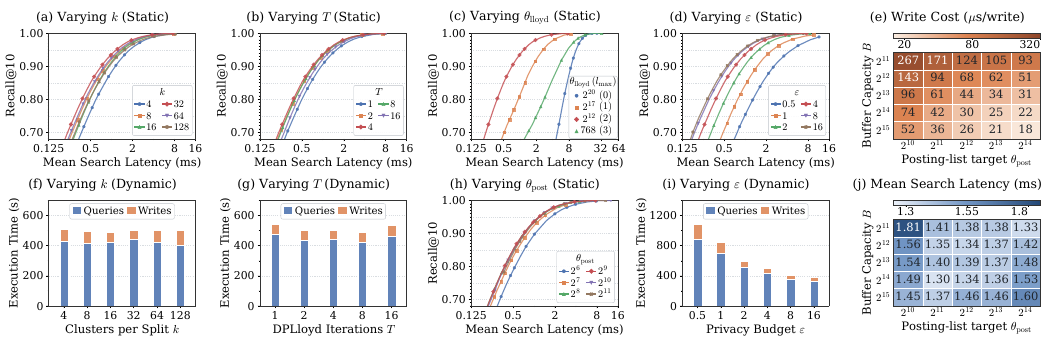}
\caption{Parameter effects and write--search trade-offs for static \mapname (SIFT1M) and dynamic \mapname (SIFT1M FS).}
\label{fig:ParameterStudy}
\end{figure*}

Figure~\ref{fig:ParameterStudy} evaluates static \mapname on SIFT1M and dynamic \mapname on SIFT1M FS.
Structural and privacy parameters retain their own static or dynamic defaults unless explicitly varied in a panel.
Static curves vary $n_{\mathrm{probe}}$.
For all dynamic experiments below, we tune search parameters at each query checkpoint to meet a Recall@10 target of 0.90.

\smallskip
\noindent\textbf{Geometry learning (\texorpdfstring{$k,T$}{k,T}).}
For static \mapname, initial increases in $k$ or $T$ generally improve search at comparable recall, but larger values can degrade it (Figure~\ref{fig:ParameterStudy}(a)--(b)).
Unreliable centroid estimates in small child clusters at large $k$, or noisier releases at large $T$ under a fixed privacy budget, can offset geometric gains (Section~\ref{sec:ParameterGuidance}).
Dynamic workload time follows a broadly similar but less regular trend (Figure~\ref{fig:ParameterStudy}(f)--(g)), as query costs depend on evolving index states and joint version resolution, while write maintenance and reconstruction add parameter-dependent costs.


\smallskip
\noindent\textbf{Coarse cluster target (\texorpdfstring{$\theta_{\mathrm{lloyd}}$}{theta-lloyd}).}
For static \mapname, $\theta_{\mathrm{lloyd}}$ sets the DPLloyd depth limit $l_{\max}$, with an intermediate depth performing best at comparable recall (Figure~\ref{fig:ParameterStudy}(c)).
Large thresholds stop DPLloyd at shallower depths, limiting geometric detail before randomized terminal refinement, whereas small thresholds extend learning to finer clusters, amplifying the relative impact of DP noise.
This trade-off supports the guidance on choosing $\theta_{\mathrm{lloyd}}$ in Section~\ref{sec:ParameterGuidance}.
Here and for $\theta_{\mathrm{post}}$ below, we focus on static experiments to isolate partitioning effects from reconstruction and continual capacity releases, whose costs also depend on $B_I$ and $B_H$.

\smallskip
\noindent\textbf{Posting-list target (\texorpdfstring{$\theta_{\mathrm{post}}$}{theta-post}).}
In Figure~\ref{fig:ParameterStudy}(h), several larger targets yield similar recall--latency curves and outperform the smallest target.
Additive padding from noisy capacity releases can raise the padding-to-data ratio of small lists, increasing dummy-entry scans.
This favors choosing $\theta_{\mathrm{post}}$ large enough to keep expected padding within a constant fraction of the target size, as advised in Section~\ref{sec:ParameterGuidance}.

\smallskip
\noindent\textbf{Privacy budget (\texorpdfstring{$\eps$}{epsilon}).}
Increasing $\eps$ improves static and dynamic search performance at comparable recall and reduces dynamic write costs (Figure~\ref{fig:ParameterStudy}(d), (i)).
By reducing noise in geometric statistics and capacity releases, a larger budget improves partition quality and reduces padding, lowering query scan and oblivious maintenance costs.

\smallskip
\noindent\textbf{Write--search trade-off.}
For simplicity, we set $B_I=B_H=B$ and jointly vary $B$ and $\theta_{\mathrm{post}}$ (Figure~\ref{fig:ParameterStudy}(e), (j)).
Section~\ref{sec:TradeoffAnalysis} analyzes the theoretical insertion--query trade-off, while write costs here also include deletions, with tombstones batched in the history buffer.
Write cost falls as either parameter increases: larger buffers amortize oblivious maintenance over more writes, while larger list targets reduce routing and capacity-release work over fewer lists.

We tune $n_{\mathrm{probe}}$ to meet the recall target, whereas the theoretical query-cost comparison fixes it.
Search latency is generally lower between the tested list-size extremes, while larger buffers become less favorable as list targets grow.
Larger $B$ allows more vectors and tombstones to accumulate before maintenance, and processing them at query time can offset savings from fewer probes.
Write-heavy workloads can benefit from larger $B$ and $\theta_{\mathrm{post}}$, while search-heavy ones should avoid very small lists or large values of both.

\section{Additional Related Work}
\noindent\textbf{Private Nearest-Neighbor Search.}
Homomorphic encryption supports similarity computation over encrypted embeddings~\cite{DBLP:journals/tbbis/EngelsmaJB22}.
Distance-comparison-preserving techniques enable search over encrypted vector indexes~\cite{DBLP:conf/scn/FuchsbauerGHO22,DBLP:conf/icde/LiuZXLYC25}, though they reveal comparison information.
Cryptographic protocols hide queries from data-holding servers and limit database disclosure to clients in single-server~\cite{DBLP:conf/uss/0030CDPRR20,DBLP:conf/ccs/LiHZ0L0C25} and non-colluding two-server settings~\cite{DBLP:conf/sp/Servan-Schreiber22}; secure multiparty computation also supports graph-based ANN traversal~\cite{ZhangEtAl2026HNSecW}.
For public corpora, private information retrieval enables query-private semantic search~\cite{DBLP:conf/sosp/HenzingerDCZ23} and graph-based ANN search~\cite{DBLP:conf/iclr/ZhouSF25}.
Other protocols combine homomorphic encryption with dummy queries and anonymization to provide DP for client queries~\cite{DBLP:journals/corr/abs-2406-06761}.
Across independent data owners, federated systems support kNN search~\cite{DBLP:journals/vldb/TongZSPFXZZCXXL25} and apply DO to data-dependent work allocation for public queries~\cite{DBLP:journals/pacmmod/ZhangWXPX24}.

\smallskip
\noindent\textbf{Oblivious Data Management.}
Early work on software protection~\cite{DBLP:conf/stoc/Goldreich87,DBLP:journals/jacm/GoldreichO96} introduced ORAM to hide memory access patterns.
Representative subsequent schemes include Path ORAM~\cite{DBLP:conf/ccs/StefanovDSFRYD13}, Ring ORAM~\cite{DBLP:conf/uss/RenFKSSDD15}, and Circuit ORAM~\cite{DBLP:conf/ccs/WangCS15}.
Alongside these general-purpose schemes, specialized FO algorithms exploit the structure of tasks like sorting~\cite{DBLP:conf/soda/AsharovCNP0S20,DBLP:conf/uss/GuWTC0S25}, random permutation~\cite{DBLP:conf/ccs/SasyJG22}, and database joins~\cite{DBLP:journals/pvldb/KrastnikovKS20,DBLP:conf/icdt/0005025}.
In addition, FO data structures such as priority queues~\cite{DBLP:conf/sp/Shi20,DBLP:conf/soda/JafargholiLS21} and maps~\cite{DBLP:conf/ccs/WangNLCSSH14,DBLP:conf/sp/MishraPCCP18,DBLP:conf/uss/TinocoGS23} support stateful operations.

To reduce potentially prohibitive FO overhead, DO~\cite{DBLP:conf/soda/ChanCMS19} instead requires access patterns on neighboring inputs to satisfy DP.
Research on DO establishes composition theorems for neighbor-preserving algorithms~\cite{DBLP:conf/eurocrypt/ZhouSCM23,DBLP:conf/innovations/ZhouZCS24} and provides algorithms for compaction, short-key sorting~\cite{DBLP:conf/soda/ChanCMS19}, database joins~\cite{DBLP:conf/citc/ChuZSC21,DBLP:journals/pacmmod/WuDH26}, and other relational operators~\cite{DBLP:journals/pvldb/QinJS0ZC22}.
DO data management also covers data structures for range queries~\cite{DBLP:conf/soda/ChanCMS19,DBLP:journals/pvldb/QiuKMNK23} and dynamic maintenance of encrypted data stores~\cite{DBLP:journals/pvldb/ZhengXWWHQLR24}.
In secure multiparty computation, which also employs oblivious execution~\cite{DBLP:conf/ccs/GordonKKKM0V12,DBLP:conf/asiacrypt/KellerS14}, allowing DP-bounded leakage can reduce protocol overhead~\cite{DBLP:conf/ccs/MazloomG18,DBLP:conf/uss/MazloomLRG20}.
Yet applications of DP or DO to ANN indexing are limited.

\section{Conclusion}
We presented \mapname, a novel ANN index for TEEs that combines DP metadata releases with oblivious processing for record-level DO.
The static index uses DPLloyd-based partitioning; dynamic maintenance routes buffered incoming vectors through the retained hierarchy, sparsely reconstructs the index, and supports continual capacity releases via Gaussian BM.
Our analysis establishes privacy and deterministic capacity-safety guarantees, with padding and noise inflation bounded.
Experiments show substantial efficiency gains over access-protected baselines.
Future work includes hybrid vector--attribute queries, distributed TEE deployments, and parallel oblivious processing on confidential GPUs.

\bibliographystyle{IEEEtran}
\bibliography{reference}

\appendices
\section{Proof of Theorem~\ref{thm:StaticPrivacy}}
\label{app:StaticPrivacy}
\begin{proof}
Fix an ordered pair $X,X'$ of neighboring preprocessed datasets and public inputs of Section~\ref{sec:SystemSecurityModel}, including any fixed public query sequence.
Preprocessing preserves replace-one adjacency and bounds all vector norms by $C$.

For privacy accounting, augment the transcript with noisy Lloyd counts and sums and data-independent initialization randomness, but not true counts, assignments, or plaintext posting lists.
Index fresh independent Gaussian draws by node and iteration.
Since each split's statistics use only its records, ancestor releases, and local updates, level-wise analysis preserves the labeled hierarchy's joint law, and traversal recovers the depth-first release order and leaf IDs.

Common prior releases and initializations fix active nodes, centroids, and unchanged vectors' assignments.
At each level and iteration, concatenate all active count vectors and sum blocks.
Each real vector contributes to at most one count coordinate and one sum block, while terminated paths contribute nothing later.
A replacement changes at most two counts by one, giving sensitivity at most $\sqrt2$, while removed and added sum contributions have norm at most $C$ each, giving sensitivity at most $2C$ even in the same sum block.

Let $L\!=\!l_{\mathrm{max}}$ be the public coarse depth.
For $L\!=\!0$, skip the coarse stage without evaluating its weights.
Otherwise, set $w_l\!=\!3\cdot4^{l-1}/(4^L\!-\!1)$, $\rho_l\!=\!(3\rho/4)w_l/(2T\!+\!1)$, and $\beta_l\!=\!(3\beta/4)w_l$ for $l\!\in\![L]$, so $\sum_lw_l\!=\!1$.
By Proposition~\ref{prop:gaussian-rdp}, count covariance $(\alpha/\rho_l)I$ and sum covariance $(2\alpha C^2/\rho_l)I$ each cost at most $\rho_l$ RDP jointly across active nodes.
Each level perturbs counts and sums $T$ times each and final child counts once with budgets $(\rho_l,\beta_l)$.
Division and projection are post-processing, and absent nodes add no cost.

For true-count fallback, fix a joint capacity release at common history $h$ with budgets $\rho_{\mathrm{cap}},\beta_{\mathrm{cap}}$ and neighboring integer counts $\mathbf n,\mathbf n'$.
Let $A\!=\!\{i:n_i\!\ne\!n_i'\}$, so $|A|\!\le\!2$ and $|n_i\!-\!n_i'|\!\le\!1$.
Set $\sigma^2\!=\!\alpha/\rho_{\mathrm{cap}}$, $\eta\!=\!\sqrt{2\sigma^2\ln(2/\beta_{\mathrm{cap}})}$, and $\mathbf Y\!=\!\mathbf n\!+\!\mathbf Z$ with $\mathbf Z\!\sim\!\mathcal N(\mathbf0,\sigma^2I)$.
Writing $F_{\mathbf v}(\mathbf y)\!=\!\max\{\mathbf v,\lceil\mathbf y\!+\!\eta\mathbf1\rceil\}$ coordinatewise, the actual capacity releases are $F_{\mathbf n}(\mathbf Y)$ and $F_{\mathbf n'}(\mathbf Y')$, where $\mathbf Y'\!\sim\!\mathcal N(\mathbf n',\sigma^2I)$.

Retain source executions on $E\!=\!\bigcap_{i\in A}\{Z_i\!+\!\eta\!>\!0\}$.
Gaussian tails and a union bound give $\Pr(E^c)\!\le\!|A|\exp(-\eta^2/(2\sigma^2))\!\le\!\beta_{\mathrm{cap}}$.
On $E$, integrality gives $\lceil Y_i\!+\!\eta\rceil\!\ge\!n_i\!+\!1\!\ge\!n_i'$ for $i\!\in\!A$, while counts coincide outside $A$.
Thus $F_{\mathbf n}(\mathbf Y)\!=\!F_{\mathbf n'}(\mathbf Y)$ on $E$ for the same candidate.

For $P\!\ll\!Q$, define $J_\alpha(P,Q)\!=\!\int(dP/dQ)^\alpha\,dQ$, allowing $P(\Omega)\!\le\!1$ to track retained mass without renormalization.
Let $P_h,Q_h$ be the actual conditional release laws and $\bar P_h(S)\!=\!\Pr[F_{\mathbf n}(\mathbf Y)\!\in\!S,\ E]$.
Comparison with $R_h\!=\!\operatorname{Law}(F_{\mathbf n'}(\mathbf Y))$ gives $\bar P_h\!\le\!P_h$, $\bar P_h\!\le\!R_h$, and $\bar P_h(\Omega)\!\ge\!1\!-\!\beta_{\mathrm{cap}}$.
Since $R_h,Q_h$ apply the fixed map $F_{\mathbf n'}$ to neighboring Gaussian laws, monotonicity in the first density and post-processing give $J_\alpha(\bar P_h,Q_h)\!\le\!J_\alpha(R_h,Q_h)\!\le\!e^{(\alpha-1)\rho_{\mathrm{cap}}}$.

To compose adaptively, let $P_t(\cdot\mid h),Q_t(\cdot\mid h)$ be the joint stage-$t$ laws.
Use retained capacity kernels and full Gaussian kernels, padding skipped stages with a fixed symbol.
Initialization and post-processing have zero cost.
Uniformly over common histories, each kernel $\bar P_t\!\le\!P_t$ loses mass at most $b_t$ and satisfies $J_\alpha(\bar P_t,Q_t)\!\le\!e^{(\alpha-1)r_t}$.
Their product $\bar P$ is dominated by the full source law $P$ and loses mass at most $\sum_tb_t$.
Writing $Q$ for the neighboring transcript law, integration under common dominating measures gives
\[
\begin{aligned}
J_\alpha(\bar P_{\le t},Q_{\le t})
&=\int \bar p_{<t}(h)^\alpha q_{<t}(h)^{1-\alpha}\\
&\quad\cdot J_\alpha(\bar P_t(\cdot\mid h),
                    Q_t(\cdot\mid h))\,dh\\
&\le e^{(\alpha-1)r_t}
       J_\alpha(\bar P_{<t},Q_{<t}).
\end{aligned}
\]
Iteration adds Gaussian costs and discarded masses under adaptive stopping and recursion without renormalization.

Across coarse levels, costs total at most $3\rho/4$, and capacity stages discard mass at most $\sum_l\beta_l\!=\!3\beta/4$ when $L\!>\!0$.
Terminal fanouts and randomized centroids use prior releases and public parameters (or public root size), adding no cost.
Their private assignments are unreleased, and fixing the hierarchy and centroids gives each unchanged vector the same final leaf.
The joint final leaf counts therefore have sensitivity at most $\sqrt2$ and at most two changed coordinates, so their capacity release satisfies the same retained-mass bound with budgets $\rho/4,\beta/4$.
Building $G$ is post-processing of released centroids.
Composition gives $\bar P(\Omega)\!\ge\!1\!-\!\beta$ and $J_\alpha(\bar P,Q)\!\le\!e^{(\alpha-1)\rho}$, also for $L\!=\!0$ with no coarse releases.

For DP conversion, let $D\!=\!d\bar P/dQ$.
The theorem's $\eps$ gives $\bar P[D\!>\!e^\eps]\!\le\!e^{-(\alpha-1)\eps}J_\alpha(\bar P,Q)\!\le\!\delta_{\mathrm{rdp}}$.
Splitting a measurable set $S$ at this threshold and charging discarded mass yields $P(S)\!\le\!\bar P(S)\!+\!\beta\!\le\!e^\eps Q(S)\!+\!\delta_{\mathrm{rdp}}\!+\!\beta$.
This holds for every ordered neighboring pair, so marginalizing auxiliary values proves $(\eps,\delta_{\mathrm{rdp}}\!+\!\beta)$-DP for released metadata, with $\beta$ charging only pair-specific exceptional probability.

For every noise realization, \texttt{SafeCapRelease} ensures $\tilde{\mathbf n}_{+}\!\ge\!\mathbf n$.
In \texttt{ObliMaterialize}, let $R\!=\!\|\mathbf n\|_1$ and $S\!=\!\|\tilde{\mathbf n}_{+}\|_1$.
Expansion yields $S\!-\!R$ assignment-tagged dummies and $R$ unassigned positions, which reversal places first.
Since real vectors precede inherited dummies, scanning fills these positions with all real vectors and assignments.
Cluster $i$ has $n_i$ real vectors and $[\tilde{\mathbf n}_{+}]_i\!-\!n_i$ dummies, so sorting and splitting preserve records and restore real-before-dummy order.
The root has only real vectors, and final compaction restores this order after concatenating $\mathcal L_{\text{asg}}$.
Induction proves capacity safety for recursive and final materializations independently of privacy tail events.

For DO, public inputs and released metadata fix the hierarchy, recursion shapes, array sizes, and loop bounds.
Preprocessing, assignments, and statistics use fixed scans and oblivious conditional moves, while compaction, aggregation, expansion, and sorting use FO primitives with public or released shapes (Section~\ref{sec:obliprimitive}).
Thus private assignments and multiplicities do not affect \texttt{ObliMaterialize}'s accesses.
$G$ and its footprint are jointly randomized post-processing of the released centroids and public parameters.

In \texttt{ANNSearch}, public queries, probe counts, and $G$ fix routing.
Each selected list is scanned to its released capacity with fixed-shape distances ($\mathbf0$ for dummies) and $K$ oblivious compare-and-swap steps per entry.
Selection and dummy handling are oblivious, and lengths for output and optional FO sorting are public.
Answers encrypted to the client expose no server-visible plaintext metadata.

These properties allow simulation of the joint execution footprint of construction and query processing for the fixed public query sequence from public inputs and the accounting transcript.
Randomized post-processing of this DP transcript yields jointly DP metadata and footprint (Proposition~\ref{prop:postprocessing}), thereby establishing $(\eps,\delta_{\mathrm{rdp}}\!+\!\beta)$-DO by Definition~\ref{def:differential-obliviousness}.
\end{proof}

\section{Proof of Theorem~\ref{thm:DynamicPrivacy}}
\label{app:DynamicPrivacy}
\begin{proof}
Fix neighboring valid write sequences from the empty index of Algorithm~\ref{alg:DynamicInsertion}, with the public schedule of Section~\ref{sec:SystemSecurityModel}.
A changed insertion or deletion creates at most one live-record substitution, whereas an update creates at most two, one per target ID.
Later common writes can reconcile these differences but introduce no further affected IDs.
Operation types determine the live count, so reconstruction inputs have equal public size and at most two substitutions.

At common prior releases, Appendix~\ref{app:StaticPrivacy}'s level-wise argument gives count and sum sensitivities $2\sqrt2$ and $4C$.
At most four counts differ by at most two, so Gaussian recalibration, per-tail allowance $\beta_{\mathrm{cap}}/4$, and an extra shift unit preserve the stage bounds by the rounding comparison below.
Summing stages bounds reconstruction's Gaussian RDP cost by $\rho_{\mathrm{rb}}$ and discarded mass by $\beta_{\mathrm{rb}}$, while final posting-list capacities use only the epoch BM budget.

For each epoch, condition on a common accounting transcript before its first BM release, including the released hierarchy, and set $H=\mathcal S.h$, $L=\lfloor\log_2H\rfloor+1$.
Public schedules fix routing and fold times: consumed insertion slots are not reused, and zero-delta folds still advance BM.
Indexed counts in $\mathcal S.\mathbf n$ for fixed writes are thus independent of fresh BM noise.
They include stale records until global version resolution, while maintenance preserves leaf assignments.

Cancel identical record contributions and pair the remaining positive and negative intervals of indexed presence in fixed bins.
A changed update yields at most two old/new pairs, one per target ID; a changed insertion or deletion yields at most one pair.
Empty intervals are allowed.
Starts may differ because new records wait in the buffer and common old records contribute to the difference only after removal on one side.
Initial differences enter at the first BM release.
For a same-ID pair, the first global resolution of a later common write ends both intervals.
If no such resolution occurs, use epoch end as their common endpoint.
The same endpoint applies to unmatched IDs, since no common write to an ID with differing presence is valid in both sequences.

Up to sign, each interval contributes $+\mathbf e_a$ at its start and $-\mathbf e_a$ at removal within the epoch.
Since nodes at a binary-tree level cover disjoint time intervals, these endpoints cancel within one node or affect at most two nodes, giving squared norm at most two.
A pair in distinct bins has disjoint coordinates and bound four, while a same-bin pair's common endpoint cancels.
Thus partial histograms have squared sensitivity at most $4L$ per substitution and $16L$ for two by $\|\mathbf u+\mathbf v\|_2^2\le2\|\mathbf u\|_2^2+2\|\mathbf v\|_2^2$.
Insertion/deletion variance $2\alpha L/\rho_{\mathrm{bm}}$ and fully dynamic variance $\sigma^2=8\alpha L/\rho_{\mathrm{bm}}$ give joint Gaussian RDP cost at most $\rho_{\mathrm{bm}}$ (Proposition~\ref{prop:gaussian-rdp}), while raw prefixes and deterministic shifts are post-processing.

Write neighboring raw prefixes as $\mathbf Y=\mathbf n+\mathbf Z$, $\mathbf Y'=\mathbf n'+\mathbf Z'$.
The $w(i)$ independent perturbations give $\operatorname{Var}(Z_j^{(i)})=w(i)\sigma^2$ (Appendix~\ref{app:BMCapacityRelease}), so choose the threshold and shift
\[
a_i=\sqrt{2w(i)\sigma^2\ln(8H/\beta_{\mathrm{bm}})},
\qquad \eta_i=a_i+1.
\]
The interval decomposition fixes at most four affected bins $A$, independently of fresh noise, with $|n_j^{(i)}-n_j'^{(i)}|\le2$.
For the source event $E=\bigcap_i\bigcap_{j\in A}\{|Z_j^{(i)}|<a_i\}$, a union bound over at most $8H$ tails, each of probability at most $\beta_{\mathrm{bm}}/(8H)$, gives $\Pr(E^c)\le\beta_{\mathrm{bm}}$ despite prefix correlations.

For fixed $\mathbf v$, let $F_{\mathbf v}$ apply both true-count fallbacks jointly to all prefixes, including unused lower bounds.
On $E$, integrality and the unit shift give, for $j\in A$,
\[
\begin{aligned}
\lceil Y_j^{(i)}+\eta_i\rceil
 &\ge n_j^{(i)}+2\ge n_j'^{(i)},\\
\lfloor Y_j^{(i)}-\eta_i\rfloor
 &\le n_j^{(i)}-2\le n_j'^{(i)}.
\end{aligned}
\]
Each fallback agrees across neighbors on $E$, including lower clipping at zero, while unchanged bins agree automatically, so $F_{\mathbf n}(\mathbf Y)=F_{\mathbf n'}(\mathbf Y)$.
With $P,Q$ the neighboring joint release laws, retain source executions on $E$ without normalization to obtain $\bar P$.
The same-map comparison in Appendix~\ref{app:StaticPrivacy} gives $\bar P\le P$, $\bar P(\Omega)\ge1-\beta_{\mathrm{bm}}$, and $J_\alpha(\bar P,Q)\le e^{(\alpha-1)\rho_{\mathrm{bm}}}$.
Actual tail boundaries use only a subset of these lower bounds, so capacities and tail maintenance share one epoch charge.
Without updates, two affected bins and unit count differences use $\ln(4H/\beta_{\mathrm{bm}})$ without the extra shift unit.

These bounds hold uniformly over common histories for at most $E_{\mathrm{max}}$ reconstructions and epochs with total allocation bounded by $(\rho,\beta)$.
Appendix~\ref{app:StaticPrivacy}'s retained-kernel composition and conversion give joint $(\eps,\delta_{\mathrm{rdp}}+\beta)$-DP for the lifetime transcript.
Public batch grouping sums consecutive deltas into one input and preserves the interval bounds; stopping an epoch early releases only a transcript prefix.
Charging each started epoch in full and pooling only unused checkpoint budgets preserves both lifetime bounds.

For every noise realization, the fallbacks ensure capacities at least true counts and $0\le\check n_j\le n_j$.
During insertion, counts cannot decrease, so new capacities cover the retained heads.
Version resolution and oblivious compaction preserve survivors before dummies, so Appendix~\ref{app:StaticPrivacy}'s invariant ensures safe tail and whole-list materialization.
Queries preserve persistent state; their public inputs, the schedule, and released hierarchies, capacities, and lower bounds fix access shapes.
All other steps use fixed-shape scans and FO primitives, so Appendix~\ref{app:StaticPrivacy}'s simulator and the joint transcript bound establish joint $(\eps,\delta_{\mathrm{rdp}}+\beta)$-DO.
\end{proof}

\section{Auxiliary Construction Procedures}
\label{app:ConstructionHelpers}
Algorithm~\ref{alg:ConstructionHelpers} gives the auxiliary procedures described in Section~\ref{sec:HierarchicalPartition}, with public RDP order $\alpha$ left implicit.

\begin{figure}[!ht]
\begin{ruledalgorithm}{Construction helpers}
\label{alg:ConstructionHelpers}
\begin{algorithmic}[1]
\setlength{\itemsep}{0.72pt}

\FunctionHeading{SafeCapRelease}%
{$\mathbf{n},\rho_{\text{cap}},\beta_{\text{cap}}$}

\State\leavevmode\label{line:cap:shift}%
$\eta_{\text{up}}\gets
\sqrt{2\alpha\ln(2/\beta_{\text{cap}})/\rho_{\text{cap}}}; \;\tilde{\mathbf{n}}\gets
\mathbf{n}+\mathcal{N}\bigl(\mathbf{0},
(\alpha/\rho_{\text{cap}})I_{|\mathbf{n}|}\bigr)$

\State\leavevmode\label{line:cap:fallback}%
$\tilde{\mathbf{n}}_{+}\gets \max\bigl\{\mathbf{n}, \lceil\tilde{\mathbf{n}} +\eta_{\text{up}}\mathbf{1}_{|\mathbf{n}|}\rceil\bigr\};\;$ \Return $(\tilde{\mathbf{n}}_{+},\eta_{\text{up}})$

\EndFunctionHeading

\vspace{0.3\baselineskip}

\FunctionHeading{ObliMaterialize}%
{$X,\mathbf{a},\tilde{\mathbf{n}}_{+},\mathbf{n}$}

\State\leavevmode\label{line:materialize:expand}%
\texttt{FOExpand} on $((\bot,i))_{i=1}^{|\mathbf{n}|}$ with multiplicities $\tilde{\mathbf{n}}_{+}\!-\!\mathbf{n}$ into array $(X^{\bot},\mathbf{a}^{\bot})$ of length $\|\tilde{\mathbf{n}}_{+}\|_1$; then reverse $(X^{\bot},\mathbf{a}^{\bot})$

\For{$p=1,\ldots,\|\tilde{\mathbf{n}}_{+}\|_1$}\label{line:materialize:scan}%
    \State\leavevmode\label{line:materialize:overlay}%
    Obliviously set $(\mathbf{x}^{\bot}_p,a^{\bot}_p)\!\gets\!(\mathbf{x}_p,a_p)$ \textbf{if} $p\!\le\!|X|\wedge \mathbf{x}_p\!\ne\!\bot$
\EndFor

\State\leavevmode\label{line:materialize:sort}%
\texttt{FOSort} $(X^{\bot},\mathbf{a}^{\bot})$ by
$\langle\mathbf{a}^{\bot},\text{dummy status},\mathsf{id}\rangle\uparrow$
($\bot$ last)

\State\leavevmode\label{line:materialize:split}%
Split sorted array into $(X_i)_{i=1}^{|\mathbf{n}|}$ by $\tilde{\mathbf{n}}_{+}$;
\Return $(X_i)_{i=1}^{|\mathbf{n}|}$

\EndFunctionHeading
\end{algorithmic}
\end{ruledalgorithm}
\end{figure}

\section{Gaussian BM Capacity Release}
\label{app:BMCapacityRelease}
\texttt{BMCapRelease} maintains one Gaussian BM per epoch with budgets $(\rho_{\mathrm{bm}},\beta_{\mathrm{bm}})$ and public horizon $\mathcal S.h$.
The state $\mathcal S$ stores current true counts $\mathbf n$; its arrays $\mathrm{ps}$ and $\widetilde{\mathrm{ps}}$ hold true and noisy partial histograms, respectively.
It also caches the latest noisy counts $\tilde{\mathbf n}$ and two-sided bound $\eta_{\mathrm{bm}}$ for tail-only maintenance.
Algorithm~\ref{alg:BMCapacityRelease} shows insertion-only calibration, with adjustments for deletions and updates in Section~\ref{sec:DynamicUpdates}.

\begin{figure}[!ht]
\begin{ruledalgorithm}{BM capacity release with
$(\alpha,\rho_{\mathrm{bm}};\beta_{\mathrm{bm}})$}
\label{alg:BMCapacityRelease}
\begin{algorithmic}[1]
\setlength{\itemsep}{0.8pt}

\Statex \textbf{Input:} Per-list count deltas
$\boldsymbol\Delta$;\quad
\textbf{Output:} Released capacities
\Statex \textbf{State:}
$\mathcal S=(h,t,\mathbf n,\tilde{\mathbf n},
\mathrm{ps},\widetilde{\mathrm{ps}},\eta_{\mathrm{bm}})$
updated in place

\vspace{0.35\baselineskip}

\FunctionHeading{BMCapRelease}%
{$\mathcal S,\boldsymbol\Delta,
\rho_{\mathrm{bm}},\beta_{\mathrm{bm}}$}%
\label{line:bm:function}

\State\leavevmode\label{line:bm:init}%
$L\!\gets\!\hspace{-1pt}
\lfloor\hspace{-0.5pt}\log_2\mathcal S.h
\hspace{-0.5pt}\rfloor\!+\!1;\hspace{-1pt}$
zero-initialize
$\mathcal S.\mathbf n,\!\mathcal S.\mathrm{ps},
\mathcal S.\widetilde{\mathrm{ps}}$
\textbf{if} $\mathcal S.t\!=\!1$

\State\leavevmode\label{line:bm:carry}%
$\mathcal S.\mathbf n\!\gets\!\mathcal S.\mathbf n
\!+\!\boldsymbol\Delta;\;
r\!\gets\!1+\text{number of trailing 1s in }
(\mathcal S.t\!-\!1)$

\State\leavevmode\label{line:bm:merge}%
$\mathcal S.\mathrm{ps}[r]\gets\boldsymbol\Delta
+\sum_{j=1}^{r-1}\mathcal S.\mathrm{ps}[j]$

\State\leavevmode\label{line:bm:noise}%
$\mathcal S.\widetilde{\mathrm{ps}}[r]\gets
\mathcal S.\mathrm{ps}[r]+
\mathcal N\!\left(
\mathbf0,(\alpha L/\rho_{\mathrm{bm}})
I_{|\boldsymbol\Delta|}
\right)$

\State\leavevmode\label{line:bm:prefix}%
$\mathcal S.\mathrm{ps}[j]\gets
\mathcal S.\widetilde{\mathrm{ps}}[j]\gets
\mathbf0_{|\boldsymbol\Delta|},\,\forall j\!<\!r;\;
\mathcal S.\tilde{\mathbf n}\gets
\sum_{j=1}^{L}\mathcal S.\widetilde{\mathrm{ps}}[j]$

\State\leavevmode\label{line:bm:bound}%
$\mathcal S.\eta_{\mathrm{bm}}\gets
\sqrt{
2\alpha L\,w(\mathcal S.t)
\ln(4\mathcal S.h/\beta_{\mathrm{bm}})
/\rho_{\mathrm{bm}}
}$

\State\leavevmode\label{line:bm:return}%
\Return
$\max\{
\mathcal S.\mathbf n,
\lceil
\mathcal S.\tilde{\mathbf n}
+\mathcal S.\eta_{\mathrm{bm}}
\mathbf1_{|\boldsymbol\Delta|}
\rceil
\}$

\EndFunctionHeading
\end{algorithmic}
\end{ruledalgorithm}
\end{figure}

At epoch start ($\mathcal S.t\!=\!1$), $\mathcal S.\mathbf n$ and both ps arrays are reset (Line~\ref{line:bm:init}).
The first $\boldsymbol\Delta$ supplies base per-list counts from \texttt{HierPart}; later insertion inputs are increments from \texttt{ObliHierRoute}.
After updating $\mathcal S.\mathbf n$, trailing 1s in $(\mathcal S.t\!-\!1)$ determine $r$.
The input and $r\!-\!1$ entries $\mathcal S.\mathrm{ps}[j]$, each covering $2^{j-1}$ BM inputs, sum to $\mathcal S.\mathrm{ps}[r]$, covering $2^{r-1}$ inputs ending at $\mathcal S.t$ (Lines~\ref{line:bm:carry}--\ref{line:bm:merge}).
The histogram is Gaussian-perturbed and stored in $\mathcal S.\widetilde{\mathrm{ps}}[r]$ (Line~\ref{line:bm:noise}), then entries $j\!<\!r$ are cleared in both arrays.
Summing all $L$ entries of $\mathcal S.\widetilde{\mathrm{ps}}$ gives $\mathcal S.\tilde{\mathbf n}$ from exactly $w(\mathcal S.t)$ stored histograms jointly covering the prefix (Line~\ref{line:bm:prefix}).
Lemma~\ref{lemma:gauss_bm_upshift} gives the two-sided bound $\mathcal S.\eta_{\mathrm{bm}}$ (Line~\ref{line:bm:bound}).
Applying this bound as an upward shift with true-count fallback releases capacities (Line~\ref{line:bm:return}).

\end{document}